\documentclass[sigconf]{acmart}
\AtBeginDocument{%
  }

\setcopyright{acmlicensed}
\copyrightyear{2018}
\acmYear{2018}
\acmDOI{XXXXXXX.XXXXXXX}
\acmConference[Conference acronym 'XX]{Make sure to enter the correct
  conference title from your rights confirmation email}{June 03--05,
  2018}{Woodstock, NY}
\acmISBN{978-1-4503-XXXX-X/2018/06}

\usepackage{tikz}
\usepackage{amsmath}
\usepackage[utf8]{inputenc}
\usepackage{newunicodechar}
\newunicodechar{≥}{\geq}

\usepackage{amssymb}  
\usepackage{pifont}

\usepackage{color,soul}
\usepackage{rotating}
\usepackage{tabularray}
\usepackage[table]{xcolor}
\usepackage{pdfpages}
\usepackage{threeparttablex}
\usepackage{graphicx}

\usepackage{acronym}
\usepackage{booktabs}
\usepackage{enumitem}
\usepackage{multirow}
\usepackage{array}
\usepackage{tabularx}
\usepackage{mdframed}
\usepackage{framed}

\definecolor{Best}{HTML}{FDE2E2}    
\definecolor{Second}{HTML}{D7E8FF}  
\definecolor{New}{HTML}{FAE29C}  

\newcommand{\no}[1]{\cellcolor{Best}{#1}}
\newcommand{\yes}[1]{\cellcolor{Second}{#1}}

\newcommand{\etal}[1]{\textit{et~al.}~\cite{#1}}

\newcommand{\revise}[1]{\textcolor{black}{{#1}}}
\newcommand{\pets}[1]{{#1}}
\renewcommand{\hl}[1]{#1}

\begin{document}

\title{Contextual Acceptability of Actions for Multiuser Cloud Privacy and Security}


\author{Eman Alhelali}
\affiliation{%
  \institution{Taibah University}
  \city{Medina}
  \country{Saudi Arabia}}
\email{ehelali@taibahu.edu.sa}

\author{Kopo Marvin Ramokapane}
\affiliation{%
  \institution{University of Bristol}
  \city{Bristol}
  \country{United Kingdom}
}  \email{marvin.ramokapane@bristol.ac.uk}

\author{Marwan H. Alhelali}
\affiliation{%
 \institution{University of Tabuk}
 \city{Tabuk}
 \country{Saudi Arabia}}
 \email{malhilaly@ut.edu.sa}

\author{Xiao Zhan}
\affiliation{%
  \institution{University of Cambridge}
  \city{Cambridge}
  \country{United Kingdom}}
  \email{xz603@cam.ac.uk}

\author{Jose Such}
\affiliation{%
  \institution{INGENIO (CSIC-Univeritat Politècnica de València)}
  \city{Valencia}
  \country{Spain}}
\email{jose.such@csic.es}

\renewcommand{\shortauthors}{Trovato et al.}

\begin{abstract}
Cloud computing has revolutionized the way users collaborate by enabling users to seamlessly work on shared resources. However, it can lead to privacy and security-related multiuser conflicts (MCs). For instance, collaborators might restrict access to a shared file without other members' consent. \revise{While prior work has identified conflict-triggering actions, the specific contextual conditions under which these conflicts are more likely to occur remain underexplored. } 
In this paper, we conduct a large-scale vignette study (n=1,000)  
\revise{examining how contextual factors influence the acceptability of collaborative cloud actions -- sharing, editing, deleting, and restricting access.} 
\revise{We quantify the differential impact of contextual factors and extract generalizable decision tree rules that can inform default settings and conflict detection mechanisms for cloud platforms.} 
\end{abstract}

\ccsdesc[500]{Computer systems organization~Cloud computing}
\ccsdesc[500]{Security and privacy~Usability in security and privacy}

\keywords{Multiuser Conflicts, Multi-party Privacy Conflicts, Interdependent Privacy, Cloud Security}



\received{20 February 2007}
\received[revised]{12 March 2009}
\received[accepted]{5 June 2009}

\maketitle

\section{Introduction}

Cloud computing enables users to collaborate on shared folders and files across devices, \revise{allowing them to} seamlessly create, share, edit, and delete resources. 
%
\revise{While such cloud-based collaboration significantly enhances productivity~\cite{susilo2017eacsip}, it also introduces security and privacy challenges.}
Previous research~\cite{nebeling2015mubox,harkous2017if,kleppmann2019local,ramokapane2022users,alhelali2023multiuser} has \revise{examined the causes, consequences, and management of multiiser conflicts (MCs) in collaborative environments.} 
\revise{These MCs frequently emerge} during activities such as file sharing, content editing, permission configuration, and resource deletion, potentially compromising the Confidentiality, Integrity, and Availability (CIA) triad. \revise{If left unresolved, MCs may result in privacy breaches, loss of trust, and psychological stress\cite{alhelali2023multiuser}.} 

\revise{Importantly, the emergence of MCs is often context-dependent: the same collaborative action may be perceived as acceptable in one situation but inappropriate in another. Existing research~\cite{harkous2017if, kleppmann2019local, ramokapane2022users, alhelali2023multiuser} has alluded to the role of contextual factors, such as relationship dynamics, perceived ownership, on how users respond to collaborative actions. For example, deleting a shared file may be regarded as relatively unproblematic when recovery mechanisms are available, yet the same action can become contentious when it is irreversible or disrupts others’ work~\cite{ramokapane2022users,alhelali2023multiuser}. However, there remains a lack of systematic examination of how context shapes users' judgments of action acceptability. We argue that perceived acceptability serves as a critical mechanism linking collaborative actions to the emergence of MCs. In other words, actions are more likely to result in conflict when they are judged to violate contextual expectations. Yet, little is known about which contextual conditions most strongly influence such judgments, and how these conditions interact with different types of collaborative actions.}

\revise{To fill this gap, we build on prior empirical work~\cite{alhelali2023multiuser} that qualitatively identified key actions associated with MCs and documented their security and privacy consequences. Extending this foundation, we shift the focus from identifying problematic actions to quantitatively understanding contexts in which these actions are perceived as unacceptable. This is crucial as predicting when actions will be deemed unacceptable enables proactive conflict prevention, supporting more effective and trustworthy cloud collaboration. To this end, we ask:}





\noindent\textit{\textbf{RQ1}} \revise{When are collaborative actions in 
cloud computing perceived as unacceptable and likely to cause MCs?}

\noindent\textit{\textbf{RQ2}} \revise{How do contextual factors influence the acceptability of these actions and the occurrence of MCs?}

\noindent\textit{\textbf{RQ3}}  \revise{What common patterns of acceptability judgments can be identified across contexts to inform the prevention of MCs?}

\revise{To answer these questions, we ran a vignette-based survey with 1,000 cloud users,} asking them about the contexts in which their cloud usage expectations are violated and the relationships wherein specific cloud actions would be considered inappropriate. \revise{Our selection of contextual factors is informed by Contextual Integrity (CI), which has been widely used to reason about privacy expectations in context. We detail our factor selection and rationale in \S\ref{sec:actionandcontextual-factor}.}


\revise{Our main contributions are: 1) We provide the first large-scale quantitative examination (n=1,000, 131 scenarios) of how contextual factors influence the acceptability of collaborative cloud actions and their susceptibility to MCs. (2) We quantify the differential impact of specific contextual factors on acceptability, revealing that consultation is the strongest predictor across all actions, while relationship type, data sensitivity, and recipients also significantly influence conflict likelihood. (3) We extract generalizable decision tree rules that can be directly implemented as conflict detection algorithms, providing actionable guidance for cloud platform designers. (4) We show that cloud collaboration uniquely involves actions (editing, deletion, access restriction) that directly affect shared work and productivity, not just privacy, differentiating it from social media and smart home contexts where sharing is the primary concern.}

\section{Background \& Related Work}

\subsection{Multiuser Privacy and Security Conflicts}

Privacy and security are no longer solely individual concerns \cite{bernd2020bystanders, geeng2019s, humbert2019survey, lampinen2011we, marsch2021won, such2018multiparty, such2016privacy, wisniewski2012fighting, yao2019privacy, yao2017privacy}. It is not only about what an individual does (i.e., actions) with or about their data, but also the impact it has on others. When an individual's actions invade others' privacy, it may lead to multi-user conflicts \cite{such2018multiparty, such2016privacy}. Consequently, many researchers have studied multi-user conflicts, \revise{primarily in other domains such as social media and smart homes}, examining how and why they occur and their consequences\revise{\cite{boyd2011social,cherubini2021forcing,hasan1your,johnson2012facebook,lampinen2011we}}. Since some consequences are severe, even affecting relationships offline, efforts have been made to detect and prevent their occurrence \cite{hasan2020automatically, hasan2018viewer, hasan2019can, ilia2015face, li2022obfuscation, li2017effectiveness, olteanu2018consensual,10.5555/3463952.3464061}.

\revise{In the cloud domain, prior studies have pointed out challenges related to shared access and collaborative file management, including multi-user privacy risks from third-party apps~\cite{harkous2017if} and coordination breakdowns in shared folders~\cite
{nebeling2015mubox}. More recently, Alhelali et al. \cite{alhelali2023multiuser} identified four initiator actions (sharing, permission setting, editing, and deleting) that commonly trigger MCs, along with their coping strategies. However, this work only qualitatively documents conflict incidents; how contextual factors shape users’ acceptability judgments and when specific actions are likely to trigger conflicts remains largely underexplored -- a gap this work addresses through a large-scale quantitative examination.}

\subsection{Usable Privacy and Security in the Cloud}
Past studies~\cite{kandukuri2009cloud,ion2011home,kaufman2009data,clark2015saw,wermke2020cloudy} examining users' perceptions of cloud privacy and security have frequently highlighted misconceptions about cloud functionality, impacting user security and privacy practices. For instance, Ion~\etal{ion2011home} found that cultural factors influence these attitudes and beliefs. Additionally, another line of research~\cite{pearson2009privacy,lin2010data,khan2021helping} has concentrated on developing tools to support users' cloud utilization. For example, Khan~\etal{khan2021helping} developed a system capable of predicting a file's perceived sensitivity and usefulness, along with the preferred management approach (keep, delete, or protect). In terms of multi-user conflicts, prior studies~\cite{Ramokapane2017Stupid,harkous2017if,ramokapane2022users} have indicated instances where users disagree on matters such as deletion, sharing, editing, app usage, and permission changes. Our study contributes to these studies by providing an understanding of the specific actions and conditions in which security and privacy concerns might arise, leading to conflicts among multiple users.

\section{Methodology}
To address our \revise{RQs, we conducted a factorial vignette-based survey using brief scenarios with systematically varied parameters to compare evaluations across conditions. This approach has been widely used in previous literature taking a contextual integrity approach to explore acceptability in different contexts~\cite{abdi2021privacy,Apthorpe18Discovering,finch1987vignette}, as it enables control over contextual factors and allows examination of sensitive scenarios that would be ethically problematic to implement in real-world settings.} 

\subsection{\revise{Ethics Statement}}
We obtained an Institutional Review Board (IRB) exemption from our institution before conducting the research. All participants gave informed consent. The study posed minimal risk as participants responded to hypothetical scenarios. 


\begin{table}[!htp]

\setlist[itemize]{topsep=0pt, partopsep=0pt, itemsep=0pt, parsep=0pt}
\centering
\scriptsize
\caption{\revise{Contextual factors we used to model contexts for Cloud MCs.}}
\renewcommand{\arraystretch}{0.8}
\begin{tabularx}{0.5\textwidth}{XX}
\hline
\parbox[t]{\linewidth}{
    \textbf{Initiators} 
    \begin{itemize}
        \item A family member
        \item A relative
        \item A close friend
        \item A distant friend
        \item A co-worker 
    \end{itemize}
    \vspace{5pt}
} & 
\multirow{5}{*}{\parbox[t]{\linewidth}{
\textbf{Recipients}\\
    \begin{itemize}
        \item Family
        \begin{itemize}
            \item A family member
            \item Relative
            \item Friend of a family member
            \item Unknown person 
        \end{itemize}
        \item Friendships
        \begin{itemize}
            \item A close friend
            \item A distant friend
            \item Friend of a friend
            \item Unknown person
        \end{itemize}
        \item Work Relationships 
        \begin{itemize}
            \item Other co-workers
            \item A manager
            \item Client
            \item Unknown person
        \end{itemize}
        \end{itemize} 
}} \\ \cline{1-1}
\parbox[t]{\linewidth}{
\textbf{Subject}
    \begin{itemize}
        \item \revise{Users in their social role} 
    \end{itemize}
        \vspace{5pt}
} & \\ \cline{1-1}
\parbox[t]{\linewidth}{
\textbf{Attribute}
    \begin{itemize}
        \item Types of data outlined in Table~\ref{table:DataType} 
    \end{itemize}
        \vspace{5pt}

} & \\ \cline{1-1}

\parbox[t]{\textwidth}{
\textbf{Conditions} 
    \begin{itemize}
        \item No Condition (i.e., null)
        \item If consulted
        \item If the agreed rules are followed
        \item If the action can be reversed
        \item If mitigation exists (depends on action):
        \begin{itemize}
            \item If there is a backup (Editing, Deleting)
            \item If the content is secured (Sharing)
        \end{itemize}
    \end{itemize}
    \vspace{5pt}
} & \\
\hline
\end{tabularx}
\label{table:CI_Parameters}
\end{table}

\subsection{\revise{Actions \& Contextual Parameters}}
\label{sec:actionandcontextual-factor}

\revise{This section describes the \textbf{\textit{actions}} and \textit{\textbf{contextual parameters}} operationalized in our factorial vignette design. Prior work indicates that MCs often emerge around specific collaborative actions~\cite{harkous2017if, kleppmann2019local, ramokapane2022users, alhelali2023multiuser}. In the cloud context, there are four \textbf{\textit{Actions}} -- \textit{sharing, editing, permission changes, and data deletion} -- that are known to create the vast majority of  multiuser conflicts in the cloud~\cite{alhelali2023multiuser}. Since perceptions of inappropriateness can signal heightened conflict risk, we examine how the acceptability of these actions varies across contexts to identify configurations more likely to give rise to MCs.}


\revise{\textbf{\textit{Contextual parameters.}} Our selection of contextual parameters is informed by  Contextual Integrity (CI)~\cite{nissenbaum2010technology}. CI is a framework for studying privacy expectations and norms~\cite{benthall2017contextual,malkin2022contextual,nissenbaum2010technology,nissenbaum2015respect,frik2025cares}. It conceptualizes privacy in terms of the appropriateness of information flows based on social norms in a specific context. CI describes information flows using five parameters: sender, information type, data subject, recipient, and transmission principle. We adopt CI for several reasons. 
CI has been 
successfully applied to study multiuser privacy contexts in other domains, including social media~\cite{abdi2021privacy,frik2025cares} and 
smart home environments~\cite{he2018rethinking}. We particularly use the following parameters:}

\textit{\textbf{Initiator (Sender in CI).}} \revise{We use the term ``initiator'' (rather than sender) following previous qualitative evidence of multiuser conflicts in the cloud~\cite{alhelali2023multiuser} to more intuitively refer to users who actively perform actions, beyond just \emph{sharing}, that create information flows. For instance, an initiator may modify the permissions of a cloud document so that it creates a flow of information to a new user who is granted permissions to access a file. Based on prior findings that relationship types (family, friends, co-workers) are involved in 95\% of cloud MCs~\cite{alhelali2023multiuser}, we operationalise initiators by their relationship to other users.}

\textit{\textbf{Subject.}} \revise{In CI, the subject represents the individual or individuals about whom the data is, defined by their role or capacity within a social context~\cite{nissenbaum2010technology}. In our study, the subject represents collaborating users in their specific social roles (e.g., family member, friend, or colleague) who co-own files and folders and whose privacy and security may be affected by collaborative actions.}


\textit{\textbf{Data Type or Attribute.}} \revise{It represents the information being operated in the cloud. We identified data types across three social contexts (family, friends, co-workers) with varying sensitivity levels, as prior work~\cite{ramokapane2022users, alhelali2023multiuser} shows data sensitivity influences MCs. We selected four data types per context, including high-sensitivity items (family finances, medical reports, contracts) and editable types for the editing action (family photos, party photos, resume/CV, finances tracker, contracts, product specs, project documents). While these contexts may overlap in practice, we treat them separately to isolate context-specific effects.} Table~\ref{table:DataType} shows all the data types we used. 

\begin{table*}[h]
\centering
\renewcommand{\arraystretch}{0.9}  
\caption{Data Types. }
\label{table:DataType}
\resizebox{0.6\textwidth}{!}{
\begin{tabular}{@{}llll@{}}
\toprule
& \textbf{Family} & \textbf{Friend} & \textbf{Co-Worker} \\
\midrule
\multirow{3}{*}{\textbf{\checkmark}} 
& Family photos & Party photos & \textit{\textbf{Agreed contract document}} \\
& \textit{\textbf{Documents to track}} & Resume/CV & Upcoming new product \\
& \textit{\textbf{family finances}} & & An old, finished project \\
\midrule
\multirow{2}{*}{\texttimes} 
& MEME videos & MEME videos & MEME videos \\
& \textit{\textbf{Medical report}} & \textit{\textbf{Medical report}} & \\
\bottomrule
\end{tabular}}
\begin{tablenotes}
\small
\item \textit{Note.} \checkmark~= editable (for Editing action); \texttimes~= uneditable. Data types in bold were considered \textbf{sensitive}.
\end{tablenotes}
\end{table*}

\textit{\textbf{Recipients.}} \revise{This parameter applies only to the \textit{Sharing} action, where data is received by parties beyond the initiator and subject. We identified four recipient types per social context based on prior work~\cite{alhelali2023multiuser}: family context (family member, relative, family friend, unknown person); friendship context (close friend, distant friend, friend-of-friend, unknown person); work context (co-worker, manager, client, unknown person).}

\textit{\textbf{Transmission Principles.}} This parameter represents conditions influencing  acceptability~\cite{nissenbaum2010technology}. We identified five conditions based on CI literature and prior study on MCs~\cite{alhelali2023multiuser}: (1) if the subject is consulted before the action is performed, (2) if the agreed group rules are followed, (3) if the performed action can be reversed, (4) if a mitigation strategy exists, and lastly (5) not specifying a condition. For the condition ``If a mitigation strategy exists,'' we considered two sub-conditions that do not apply to all actions: (i) If there is a backup (i.e., for editing and deleting) and (ii) if the content is secured (i.e., for sharing). These conditions capture common conflict triggers (lack of consultation, rule violations, irreversibility) and mitigation factors identified in previous research~\cite{alhelali2023multiuser}.

\subsection{Survey Instrument}
\label{subsec:survey-instrument}
\revise{Our survey contains} three sections. The first section explained the purpose of the study and obtained consent from participants. The second section \revise{presented vignette-based scenarios}, and the last section focused on collecting other demographics information (e.g., cloud usage) and concluding the study.

\revise{In terms of the scenarios, we initially developed 131 scenarios by combining frame sentences with contextual parameter values shown in Table~\ref{table:CI_Parameters}, as illustrated in the example below.}

\revise{\textit{``In the cloud, assume that you and your friends have a shared folder that contains your [party photos]. How acceptable would it be for you if [one of your close friends] [shared] it with [a close friend], under the following conditions: [List of conditions]}''}

All scenarios used in this study are provided as supplementary material accompanying this paper. The first 80 scenarios centered on sharing, taking into account initiators, data types, recipients, and transmission principles. The next set of 20 scenarios focused on permission settings (specifically restricting access), followed by 20 scenarios on deletion, and finally, the last 11 scenarios focused on editing. The variation in the number of scenarios was deliberate, as we aimed to include only relevant scenarios feasible in the cloud environment. For example, both permission settings and deletion had 20 scenarios each since they do not involve recipients, and thus, have initiators but lack recipients. Editing had fewer scenarios because certain data types were not considered editable. For each scenario, \revise{participants rated acceptability on a} 
5-Likert scale ranging from\revise{ ``Completely Unacceptable'' (1) to ``Completely Acceptable" (5).}
\revise{To reduce the cognitive load, we divided the scenarios into five blocks (four blocks of 26 scenarios and one block of 27).} 
Each block contains scenarios from two actions (e.g., block 1 contains scenarios from sharing and editing) only, allowing participants to focus on a limited set of contextual variations. Participants were randomly assigned to one block. Each block also included two attention checks to ensure response quality.


\subsection{Pilot Study}
To enhance the interpretability of our survey and ensure the realism of scenarios, we conducted a pilot study with fifty (50) participants. It enabled us to determine whether the phrasing of the scenarios was clear to participants, and whether the timing was appropriate. Also, we rephrased some of the scenarios, and removed scenarios related to permission setting (remove access) and kept scenarios related to permission setting (restrict access) because the results were the same whether access was removed or restricted. Data collected from the pilot study was only used to improve the survey, and were excluded from the final analysis.


\subsection{Procedure and Data Reliability}
We created and deployed our survey on Qualtrics, and then recruited participants through Prolific. Prolific was chosen for its diverse participant pool and superior data quality compared to other online research platforms~\cite{peer2017beyond, tang2022replication}. To ensure \revise{a sufficient sample size} 
to detect how likely conflicts may occur, we conducted a 
power analysis~\cite{fitzner2010sample} \revise{-- a method for determining the minimum sample needed to detect an effect of a given size with sufficient statistical confidence.} 
\revise{Using the R programming language}~\cite{preacher2006computing}, 
\revise{we identified a minimum of }
111 \revise{participants} per block at 80\%, 123 at 85\%, and 138 at 90\%; G*Power~\cite{kang2021sample}, 
suggested 160 participants per block (effect size =0.3, power=0.95, error proportion = 0.04, two-tailed test). 
We therefore targeted at least 160 participants per block, giving a total minimum of 800 participants.

For data quality purposes, we implemented four well-established and commonly used quality control measures \cite{chyung2018evidence,kim2019straightlining,mason2012conducting,paas2018please,peer2014reputation}. First, we spread two attention checkers across each set \cite{mason2012conducting,paas2018please}, so each participant had to answer (one after every nine scenarios). Second, we used reverse coding method on one of the Likert questions in order to prevent and detect straight-lining responses from participants \cite{chyung2018evidence,kim2019straightlining}. Third, we randomized the sets and also scenarios and options inside each set to ensure that each participant answered the survey in a random manner and the number of participants was the same for each scenario. Lastly, we only recruited participants with at least 50 submissions and an approval rate of 95\% or more as recommended by previous literature \cite{peer2014reputation}.


The survey was randomly distributed to 1450 Prolific workers, with each participant completing either 26 or 27 questions. On average, participants spent 14 minutes completing the survey and were compensated \$2.60 USD.
From the 1450, 365 participants failed one or both of the attention checkers or the reverse-coded question. Moreover, 85 participants were further excluded due to incomplete data. All these participants' data was removed from the analysis, resulting in a final dataset of 1,000 responses, with 200 responses for each block (higher than the minimum sample size of 800 participants). Table~\ref{table:Demographics} offers a summary of the participants' demographics.

\subsection{Data Analysis}
\label{subsec:analysis}

\revise{To address RQ1, we computed the mean acceptability score for each action across contextual parameter combinations and visualized these patterns using heatmaps to identify contexts associated with lower acceptability. This approach is consistent with prior research examining context-dependent privacy judgments in other domains~\cite{abdi2021privacy,frik2025cares,Apthorpe18Discovering,apthorpe2019evaluating}. }


We then conducted non-parametric Wilcoxon signed-rank tests~\cite{lowry2014concepts} to statistically measure the effect of contextual parameters (initiators, transmission principles, and recipients) on different Actions (RQ2). This non-parametric test was chosen because our Likert-scale data are ordinal and do not meet the assumptions required for parametric tests, and it has been widely applied in similar studies (e.g.,~\cite{apthorpe2019evaluating,minaei2022empirical}). To measure this effect, we averaged the acceptability scores for each parameter group and calculated the percentage of participants who rated acceptability higher. \pets{In addition, we applied Holm-Bonferroni correction~\cite{holm1979simple} against an initial $\alpha=0.05$ to adjust the p-values to account for multiple comparisons. All the p values reported in the results section are the adjusted ones after correction. 
The complete set of p values before and after being Holm-adjusted is provided in Appendix~\ref{app:holm}. }


\revise{To identify general rules of acceptability that can predict when collaborative actions are likely to cause MCs (RQ3), }we employed a decision tree analysis, an interpretable machine learning approach that models how combinations of contextual factors reflect user judgments of acceptability. Decision trees are particularly well-suited for eliciting specific and generalisable rules of acceptability because they automatically identify interactions between parameters and express them in human-readable ``if-then'' rules. This approach has been used in previous critical incident studies to uncover contextual patterns in security and privacy decision making (e.g.,\cite{hu2012multiparty}). Details about the decision tree modeling process are in \S\ref{subsec:rules}.

\section{RESULTS}
This section presents our findings. We first report average acceptability scores and the Wilcoxon signed-rank tests for each \textit{Action}, \revise{followed by interpretable rules extracted from the decision tree analysis.}


\subsection{Acceptability (RQ1) and Parameter Influence (RQ2)}\label{subsection 4.1}


\begin{figure}[!htp]
\centering 
\includegraphics[width=0.5\textwidth]{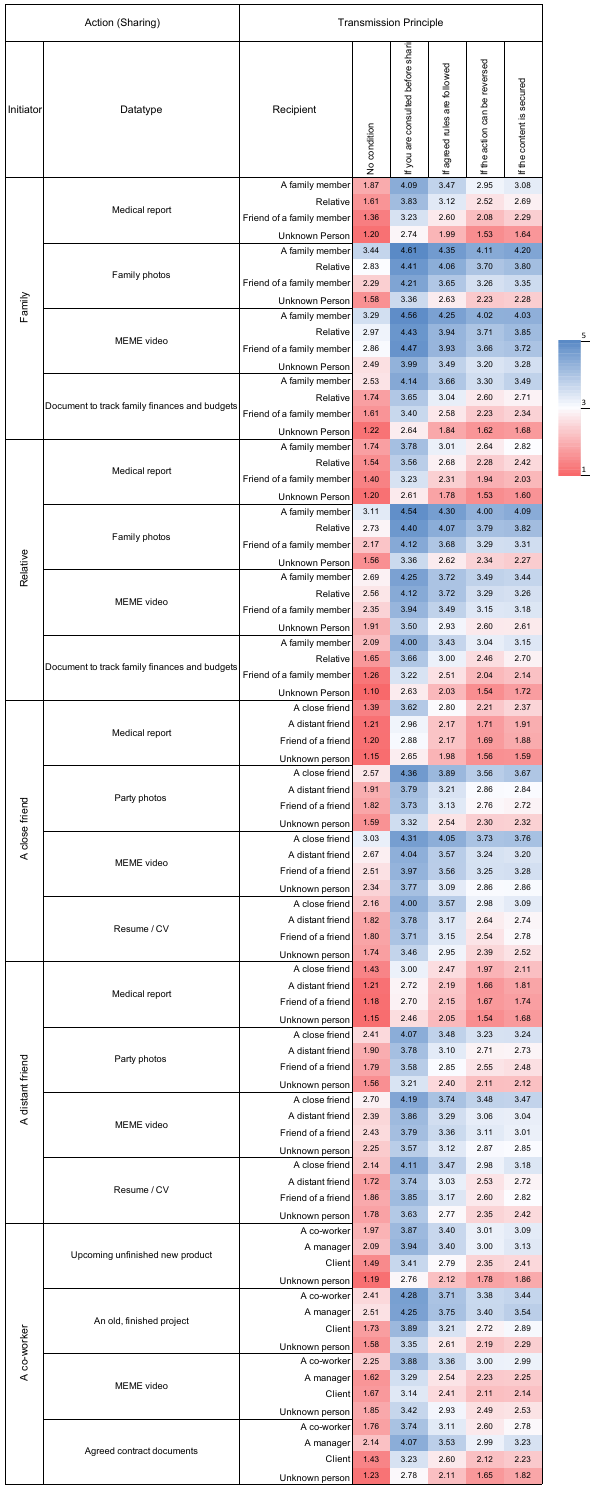}
\caption{Average acceptability scores for Sharing}
\Description{Heat map showing average acceptability ratings for sharing different datatypes with different recipients from different initiators under different transmission principles. Rows group sharing scenarios by initiator and datatype, while colors represent average acceptability ratings from 1 to 5, with red indicating lower acceptability, white indicating moderate acceptability, and blue indicating higher acceptability.}
\label{fig:Sharing}
\end{figure}

\subsubsection{Sharing}
In terms of sharing (i.e., Figure~\ref{fig:Sharing}), our analysis suggests that sharing datatypes perceived to be sensitive is less acceptable regardless of the recipient. For example, when data type is ``medical report” and ``Document to track family finances and budgets,” it leads to very low acceptability for most of the scenarios that involve them regardless of the recipient. In a workplace, ``Upcoming unfinished new product” and ``Agreed contract documents” have very low acceptability when the recipients are clients and unknown persons. Sharing ``MEME videos” showed high acceptability outside work (3.50 - 4.56) context while in work contexts is less acceptable (1.62 - 3.36) unless one has been consulted (3.14 – 3.88). Our results also suggests that acceptability is dependent on the recipient regardless of the sensitivity of the data types. For instance, we observed low acceptability when the recipient is unknown (1.10 – 3.99) and high when it is a close person like a family member (1.74 - 4.61), or a manager (2.14 – 4.28) in the context of work regardless of the data type being shared or transmission principles.

\begin{figure}[htp]
\centering 
\includegraphics[width=0.45\textwidth]{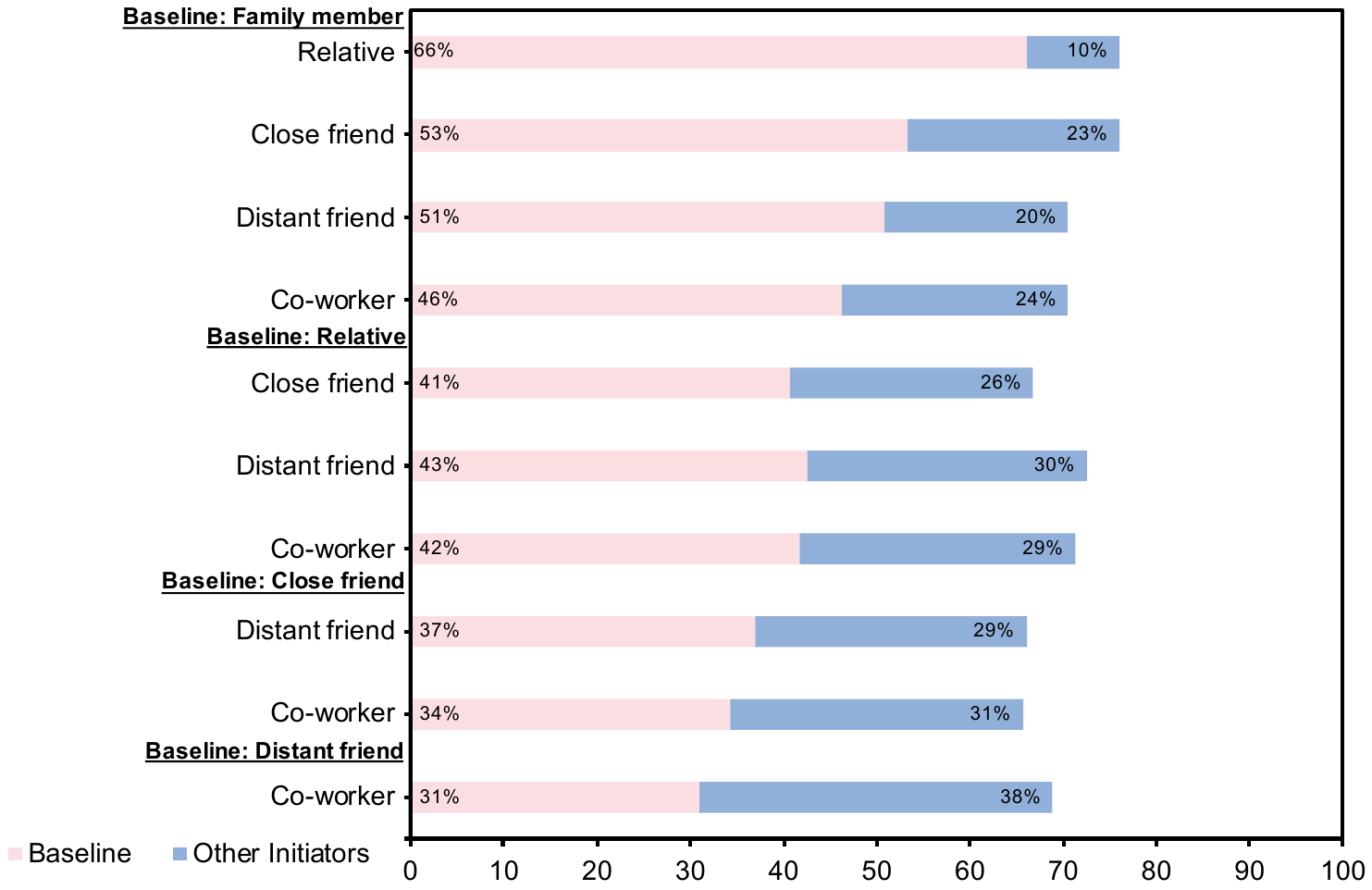}
\vspace{-5pt}
\caption{Effect of initiators on acceptability for sharing: The percentage of cases when comparing between initiators.}
\Description{Horizontal stacked bar chart showing the effect of initiators on sharing acceptability based on pairwise Wilcoxon signed-rank tests. Pink represents the baseline initiator and blue represents the other initiator. Percentages indicate the proportion of cases in which the corresponding initiator had significantly higher acceptability than the other initiator.}
\label{fig:Sharingin}
\end{figure}

\paragraph{Wilcoxon Signed-rank Tests - Initiators.} (Figure~\ref{fig:Sharingin}) To evaluate the effect of initiators on the acceptability of scenarios, we first used ``family member'' as a baseline (baseline = Family) and ranked it against other initiators. We found that ``a family member'' as an initiator had significantly higher acceptability score in $\geq$ 46\% of cases \pets{(all $p$\footnote{Recall that all p values reported in this section are those after Holm-bonferroni correction. See Appendix~\ref{app:holm} for p values before and after correction.} $<$ .001)}. However, when the baseline=``relative'' and ranked against the other initiators, ``relative'' scored significantly higher acceptability in $\geq$ 47\% of cases \pets{($p$ $\leq$ .043)}. When the baseline=``close friend'' and ranked against ``distant friend'' and ``co-worker,'' it scored higher acceptability $\geq$ 37\% and $\geq$ 34\% of the cases ; however, neither comparison was statistically significant (Holm--Bonferroni-adjusted \pets{($p \geq .106$)}. Lastly, \pets{the difference between ``distant friend'' and ``co-worker'' was not significant.} 
Overall, our results suggest that sharing is less likely to cause conflicts when the initiator is a family member (ranked top), but more likely to lead to conflicts when it is a distant friend (ranked bottom).

\begin{figure}[htp]
\centering 
\includegraphics[width=0.5\textwidth]{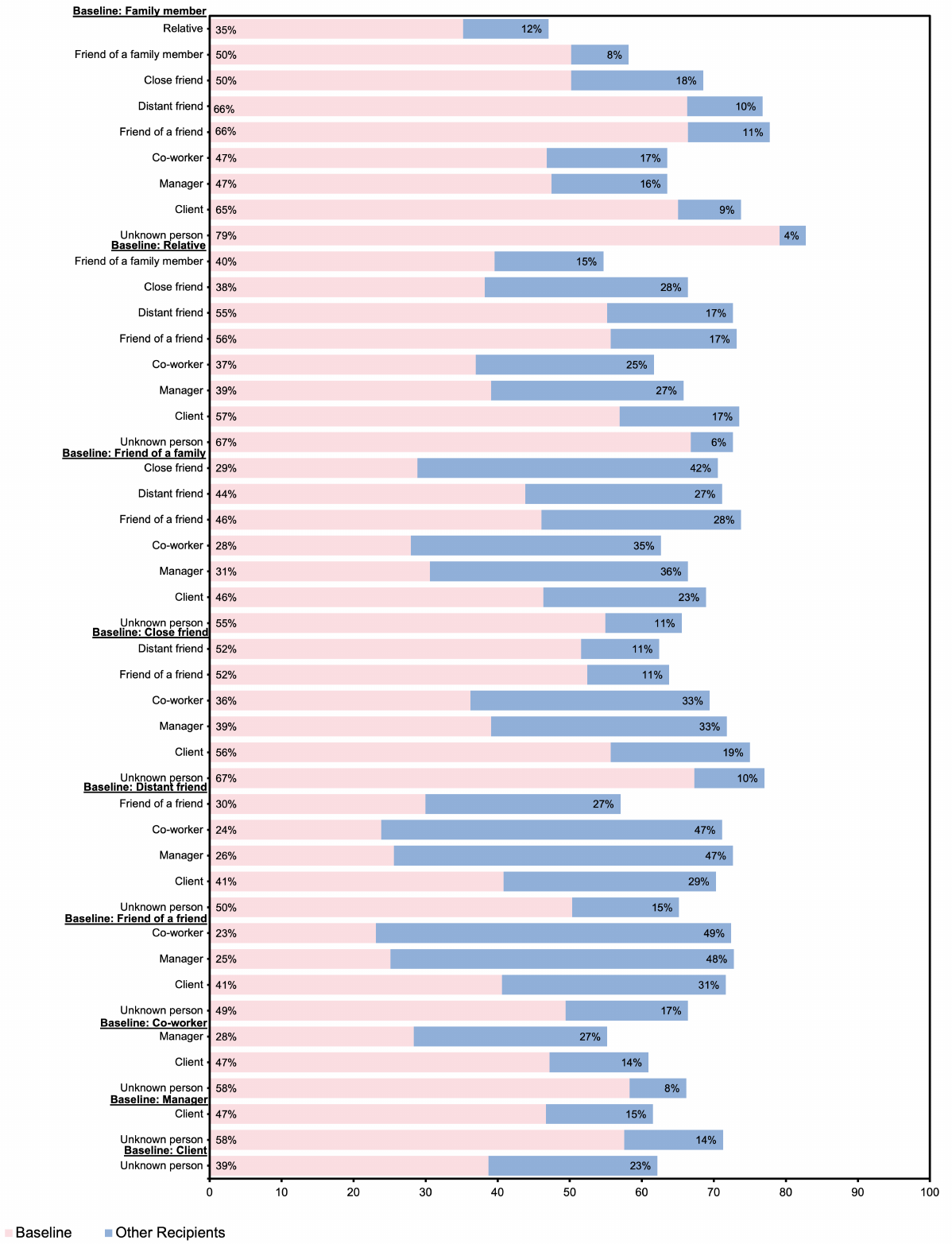}
\vspace{-5pt}
\caption{Effect of recipients on acceptability for sharing: The percentage of cases when comparing between recipients.}
\Description{Horizontal stacked bar chart showing the effect of recipients on sharing acceptability based on pairwise Wilcoxon signed-rank tests. Pink represents the baseline recipient and blue represents the other recipient. Percentages indicate the proportion of cases in which the corresponding recipient had significantly higher acceptability than the other recipient.}
\label{fig:Sharingre}
\end{figure}

\paragraph{Wilcoxon Signed-rank Tests - Recipients.} For recipients (Figure~\ref{fig:Sharingre}), we began with a family member as a baseline and compared it to other recipients. We found that when the recipient is ``a family member," acceptability is significantly higher in $\geq$ 35\% of all cases \pets{(all $p$ $<$ .001)}. When the baseline is ``Relative" and ranked against other recipients, it significantly outperforms them, scoring higher acceptability in at least $\geq$ 37\% of cases \pets{(all $p$ $<$ .001)}. 
When ranking ``friend of a family" against ``distant friend," ``friend of a friend," ``client," and ``unknown person," it scores higher acceptability against all of them in at least 44\% of cases but ranks lower against ``close friend,” ``co-worker,” and ``manager”; \hl{however, the comparison with ``manager'' was not statistically significant (Holm--Bonferroni-adjusted $p = .748$).} When the baseline is ``close friend" and compared to other recipients, it significantly ranks higher with higher acceptability in at least 36\% of cases \hl{for the significant comparisons (Holm--Bonferroni-adjusted $p < .001$), while comparisons with ``co-worker'' and ``manager'' were not significant ($p = 1$ and $p = .670$, respectively).}

In the comparison of ``distant friend" against other recipients, it only ranks higher than ``friend of a friend,” ``client,'' and “unknown person,” scoring higher acceptability in $\geq$ 30\% of cases but ranks lower against "co-worker" and ``manager," both scoring higher acceptability in 47\% of cases \hl{(all Holm--Bonferroni-adjusted $p < .001$); the comparison with ``friend of a friend'' was not significant ($p = 1$)}. ``Friend of a friend" as a baseline ranks higher than ``client” and ``unknown person” in at least 41\% of cases but lower against ``co-worker” and ``manager” ;\hl{ the comparisons with ``co-worker,'' ``manager,'' and ``unknown person'' were significant (Holm--Bonferroni-adjusted $p < .001$), while ``client'' was not ($p = .076$).}

When comparing the recipient ``co-worker" with ``client," "manager," and ``unknown person,'' it ranks higher than all of them, with a higher acceptability in at least 28\% of cases, similar to ``manager" (27\%); \hl{the comparisons with ``client'' and ``unknown person'' were significant (Holm--Bonferroni-adjusted $p < .001$), while ``manager'' was not ($p = 1$). }However, when the baseline is ``Manager" and ranked against ``client" and ``Unknown person,” the ``manager" ranks higher than both, scoring a higher acceptability in $\geq$ 47\% of cases;\hl{ both comparisons were statistically significant (Holm--Bonferroni-adjusted $p < .001$)}. Finally, when comparing ``Client" against ``unknown person," client ranks higher with a higher acceptability score in 39\% of cases \hl{(Holm--Bonferroni-adjusted $p < .001$)}. Overall, our rankings suggest that sharing with a recipient who is considered closer is less likely to cause conflicts than with someone considered distant (i.e., distant friend and unknown person). Sharing with a family member, relative, or close friend is more acceptable.

\begin{figure}[hbt]
\centering 
\includegraphics[width=0.5\textwidth]{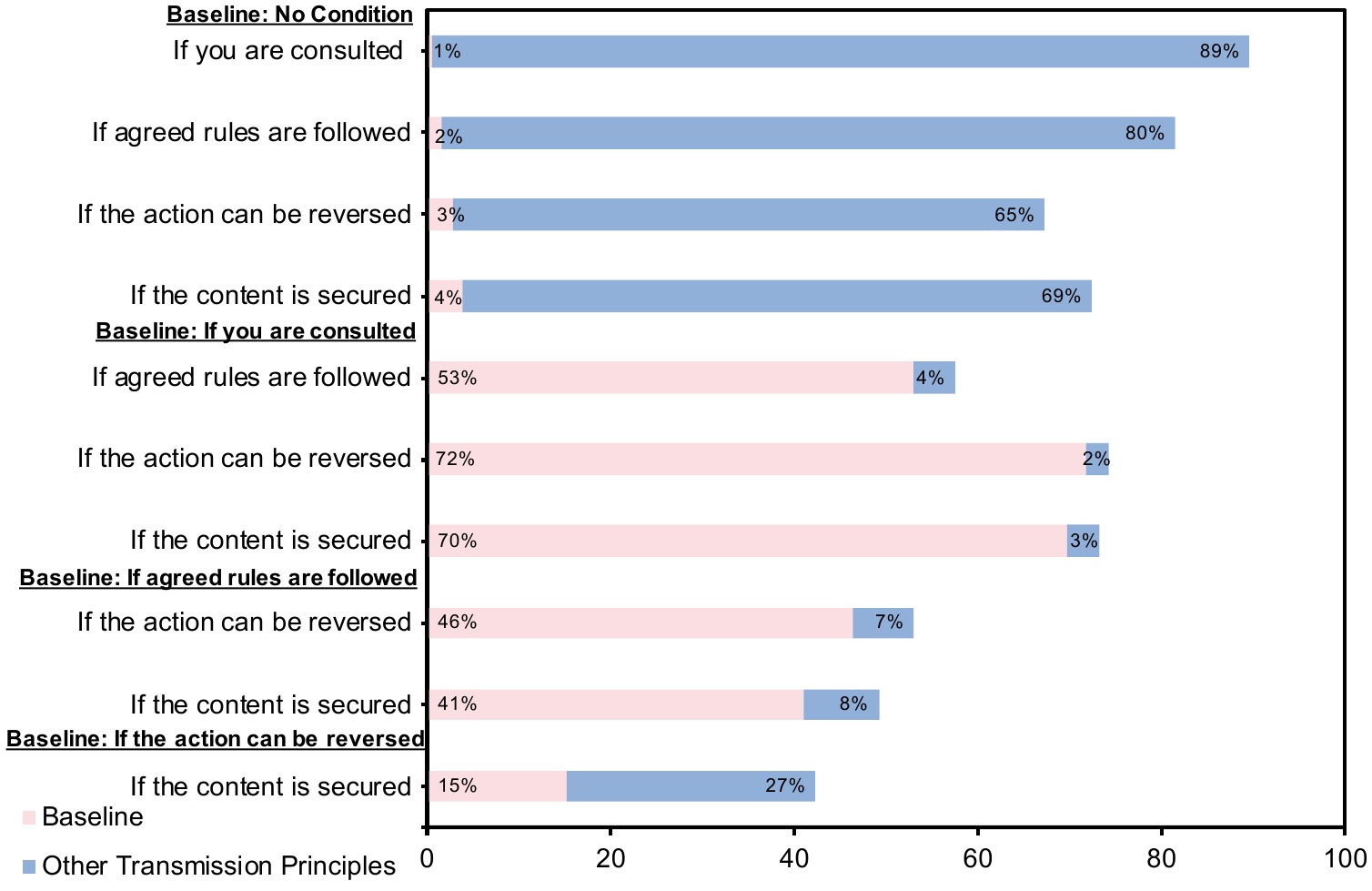}
\vspace{-5pt}
\caption{Effect of transmission principles on acceptability for sharing.}
\Description{Horizontal stacked bar chart showing the effect of transmission principles on sharing acceptability based on pairwise Wilcoxon signed-rank tests. Pink represents the baseline transmission principle and blue represents the other transmission principle. Percentages indicate the proportion of cases in which the corresponding transmission principle had significantly higher acceptability than the other transmission principle.}
\label{fig:Sharingtp}
\end{figure}

\paragraph{Wilcoxon Signed-rank Tests - Transmission Principles.} (Figure~\ref{fig:Sharingtp}) We performed the same procedure for transmission principles, when the baseline= ``No condition’’, “no condition” ranks lower than all the other principles, being acceptable only in not more than 4\% of the cases. However, when baseline=``if you are consulted’’ is ranked against other principles, it scores higher acceptability in $\geq$ 53\% of cases. If baseline=`` if agreed rules are followed’’ is ranked against ``if the action can be reversed’’ and ``if the content is secured,’’  it scores higher acceptability against both principles, 46\% and 41\% of the cases, respectively. And lastly, when ``if the action can be reversed’’ is compared against ``if the content is secured'', it ranks lower, ``if the content is secured'' has higher acceptability in 27\% of the cases.\hl{ All transmission principles differed significantly in acceptability from one another (all Holm--Bonferroni-adjusted $p < .001$)}. These results indicate that adding no transmission principles (ranked lowest) is more likely to lead into conflicts than having other principles. However, consulting others (ranked top) before sharing is likely to reduce the chances of having conflicts.

\begin{figure}[htp]
\centering 
\includegraphics[width=0.45\textwidth]{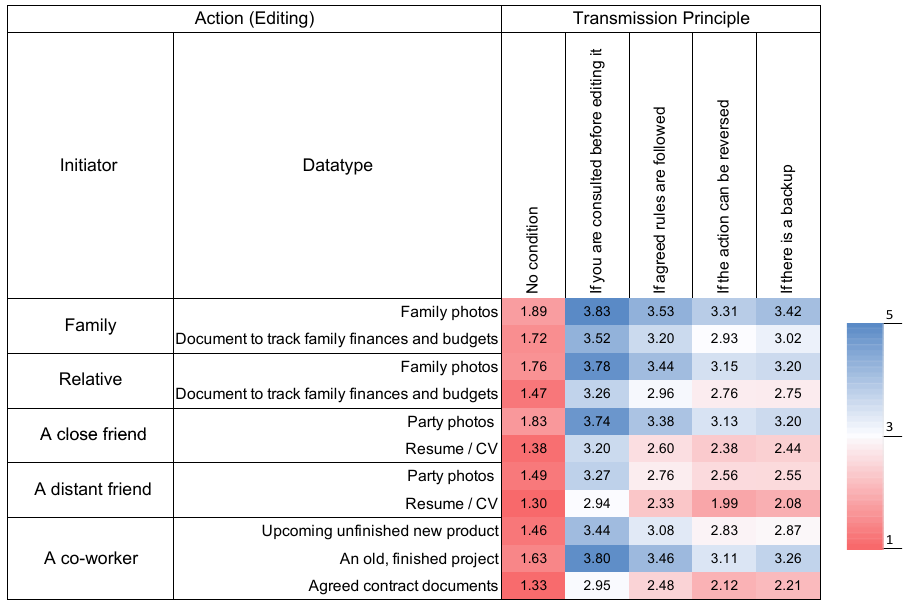}
\vspace{-5pt}
\caption{Average acceptability scores for Editing}
\Description{Heat map showing average acceptability ratings for editing different datatypes from different initiators under different transmission principles. Rows group editing scenarios by initiator and datatype, while colors represent average acceptability ratings from 1 to 5, with red indicating lower acceptability, white indicating moderate acceptability, and blue indicating higher acceptability.}
\label{fig:Editing}
\end{figure}

\subsubsection{Editing}
In Figure~\ref{fig:Editing}, we present the average acceptability scores for various initiators, data types, and transmission principles related to editing. Our analysis reveals that acceptability is significantly low when no conditions are applied (1.30 – 1.89) and notably higher when individuals are consulted before editing (2.94 – 3.83).
In general, editing is more acceptable when performed by family members (1.72 – 3.83) and relatives (1.47 - 3.78) compared to friends and co-workers. Moreover, certain data types, such as ``Resume/CV" (1.30 – 2.44) and ``Agreed contract document" (1.33 – 2.95), are less acceptable for editing, even when some transmission principles are applied. Interestingly, the acceptability of editing party photos varies; it is higher when the initiator is a close friend (1.83 – 3.74) and lower when it is a distant friend (1.49 – 3.27).

\begin{figure}[hbt]
\centering 
\includegraphics[width=0.5\textwidth]{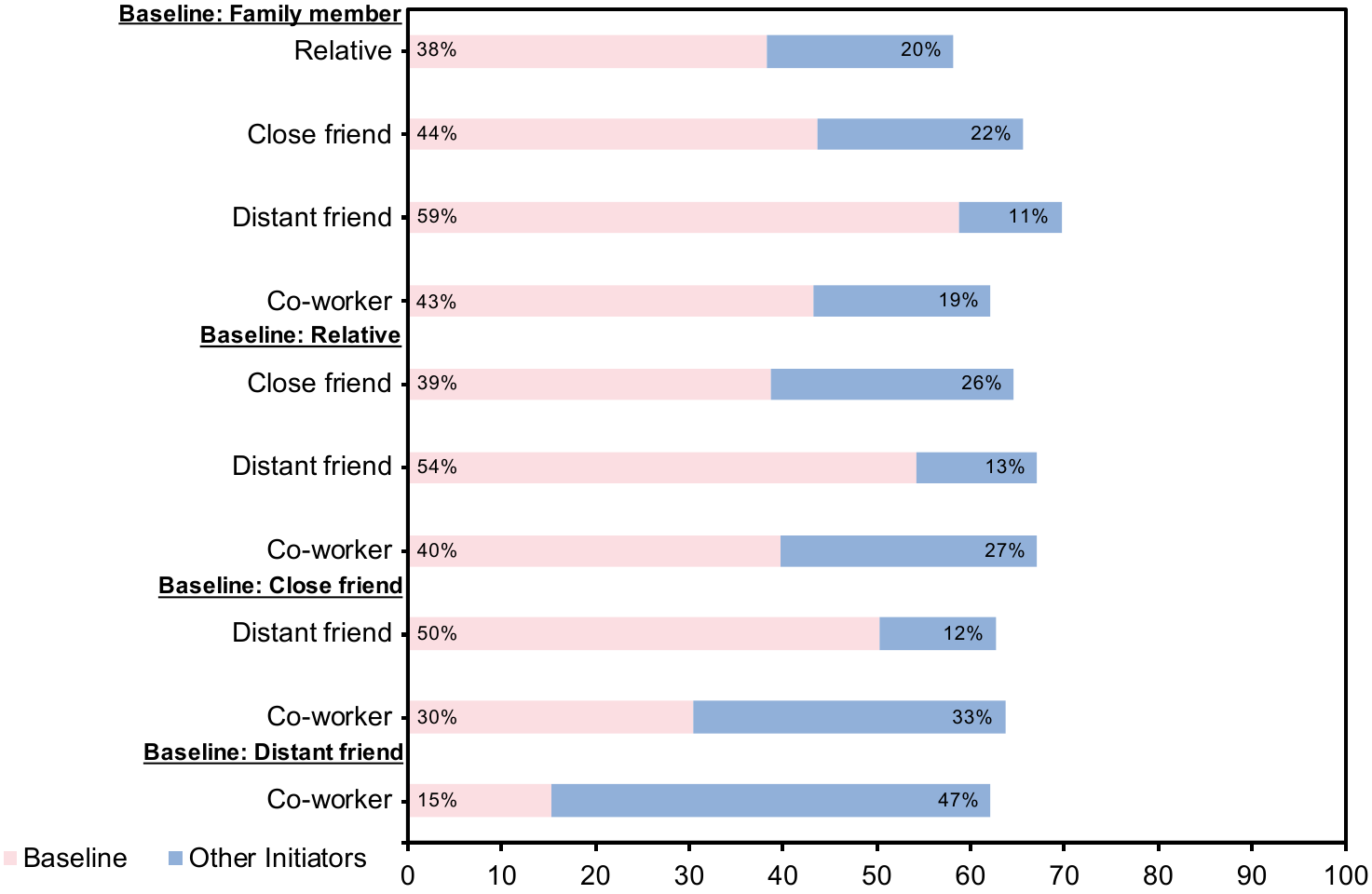}
\vspace{-5pt}
\caption{Effect of initiators on acceptability for editing: The percentage of cases when comparing between initiators.}
\Description{Horizontal stacked bar chart showing the effect of initiators on editing acceptability based on pairwise Wilcoxon signed-rank tests. Pink represents the baseline initiator and blue represents the other initiator. Percentages indicate the proportion of cases in which the corresponding initiator had significantly higher acceptability than the other initiator.}
\label{fig:Editingin}
\end{figure}

\paragraph{Wilcoxon Signed-rank Tests - Initiators.} To determine whether there is a significant difference between initiators regarding the acceptability of Editing, we started with ``a family member" as the baseline and then compared it against all other initiators (Figure~\ref{fig:Editingin}). We found that ``a family member" resulted in significantly higher scores of acceptability in $\geq$ 38\% of cases compared to other initiators. When the baseline is set to ``relative" and is compared against the remaining initiators, it ranks higher than all of them, scoring higher acceptability in at least 39\% of the cases. In the ranking of ``close friend" against ``distant friend" and ``co-worker," it ranks higher than ``distant friend,'' scoring higher acceptability in 50\% of cases, but lower against ``co-worker," which scored higher acceptability in 33\% of the cases. Lastly, in the comparison of ``distant friend" against ``co-worker," ``co-worker" results in significantly higher scores of acceptability in 47\% of cases. \hl{Across initiator comparisons, significant differences were found (Holm--Bonferroni-adjusted $p < .001$), except for Family Member vs. Relative ($p = .085$), Relative vs. Close Friend, Relative vs. Co-worker, and Close Friend vs. Co-worker (all $p = 1$).} Overall, when initiators are considered closer relationship-wise (e.g., Family), their edits are more likely to be accepted than those from others, thus leading to fewer conflicts. Edits from a distant friend are more likely to cause conflicts than edits from anyone else.


\begin{figure}[!hbt]
\centering 
\includegraphics[width=0.5\textwidth]{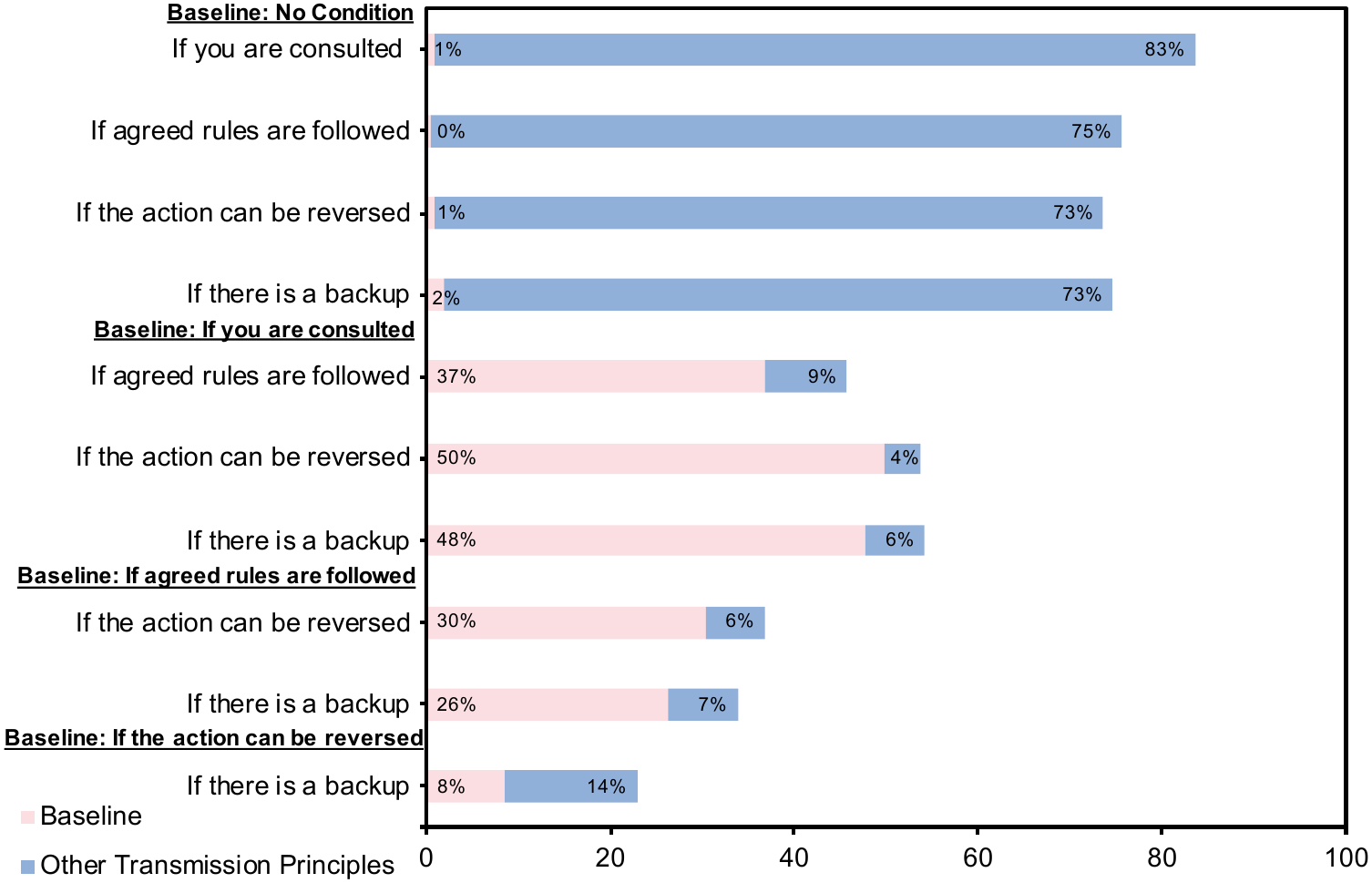}
\vspace{-5pt}
\caption{Effect of transmission principles on acceptability for editing.}
\Description{Horizontal stacked bar chart showing the effect of transmission principles on editing acceptability based on pairwise Wilcoxon signed-rank tests. Pink represents the baseline transmission principle and blue represents the other transmission principle. Percentages indicate the proportion of cases in which the corresponding transmission principle had significantly higher acceptability than the other transmission principle.}
\label{fig:Editingtp}
\end{figure}

\paragraph{Wilcoxon Signed-rank Tests - Transmission Principles.} We also performed the same procedure for transmission principles (Figure~\ref{fig:Editingtp}). We first compared the effect of having no transmission principles (baseline=``no condition") against having other transmission principles and found that ``no condition" ranks lower than all the other principles; adding transmission principles results in higher acceptability than ``no condition” in $\geq$ 73\% of cases. When comparing ``if you are consulted" with other principles, it scores higher acceptability in $\geq$ 37\% of cases. When the baseline is ``if agreed rules are followed" and ranked against the remaining principles, it resulted in significantly higher acceptability in $\geq$26\% of cases. Lastly, we compared ``if the action can be reversed" against ``if there is a backup" and found that "if there is a backup" scores higher acceptability than ``if the action can be reversed" in 14\% of the cases. \hl{All transmission principles differed significantly in acceptability (all Holm--Bonferroni-adjusted $p < .001$), except when comparing ``Reversible'' against ``Backup'' ($p = .567$).} Overall, this indicates that having no transmission principles is likely to result in conflicts than adding some. Moreover, consulting others or following the agreed rules around editing is less likely to result in conflicts. In cases where changes can be reverted back, it is still the least preferred option compared to consulting others, following rules, and having a backup.

\begin{figure}[!htp]
\centering 
\includegraphics[width=0.40\textwidth]{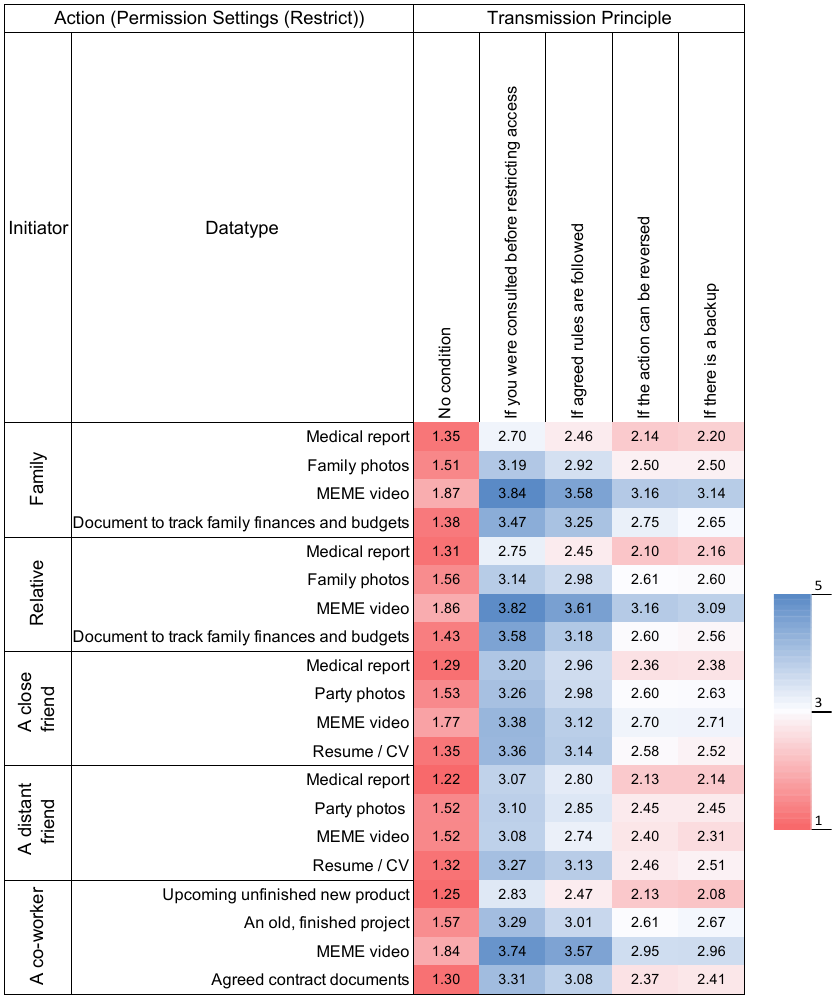}
\vspace{-5pt}
\caption{Average acceptability scores for changing permission settings (restricting)}
\Description{Heat map showing average acceptability ratings for changing permission settings different datatypes from different initiators under different transmission principles. Rows group editing scenarios by initiator and datatype, while colors represent average acceptability ratings from 1 to 5, with red indicating lower acceptability, white indicating moderate acceptability, and blue indicating higher acceptability.}
\label{fig:Restricting}
\end{figure}

\subsubsection{Permission setting}
In the context of permission settings (i.e., Figure \ref{fig:Restricting}), the `no condition' condition yielded low acceptability scores (1.22 – 1.87), followed by `if there is a backup' (2.08 – 3.14) and `if the action can be reversed' (2.10 – 3.16). Changing permissions becomes more acceptable when individuals have been consulted (2.70 – 3.84).
Regarding data types, restricting access to a `Medical report' (1.22 – 3.20) is deemed less acceptable compared to other data types outside the workplace context. Conversely, restricting access to an `Upcoming unfinished new product' (1.25 – 2.83) is less acceptable in a workplace context. Moreover, restricting access to `MEME videos' is generally more acceptable in both contexts, regardless of the initiator and transmission principles.


\begin{figure}[!htp]
\centering 
\includegraphics[width=0.5\textwidth]{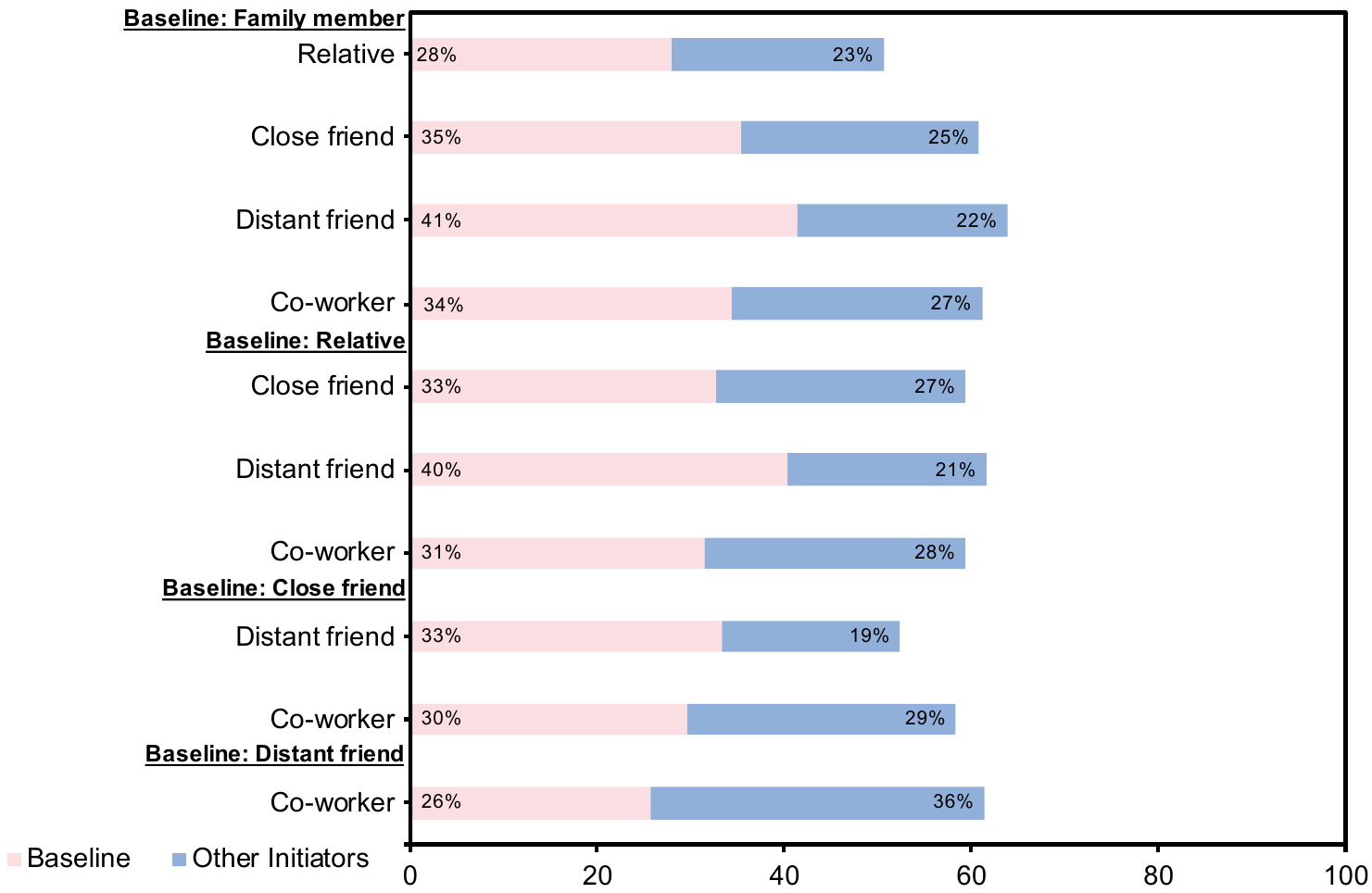}
\vspace{-5pt}
\caption{Effect of initiators on acceptability for permission settings}
\Description{Horizontal stacked bar chart showing the effect of initiators on permission settings acceptability based on pairwise Wilcoxon signed-rank tests. Pink represents the baseline initiator and blue represents the other initiator. Percentages indicate the proportion of cases in which the corresponding initiator had significantly higher acceptability than the other initiator.}
\label{fig:Restrictingin}
\end{figure}

\paragraph{Wilcoxon Signed-rank Tests - Initiators.} Like other actions, we determined whether there is a significant difference between initiators when access is restricted (Figure~\ref{fig:Restrictingin}). Starting with ``a family member" as a baseline compared to other initiators, ``a family member” resulted in significantly higher scores of acceptability in $\geq$ 28\% of cases. \hl{Regarding the Holm--Bonferroni correction, when ``family member'' was the baseline, the comparison with ``distant friend'' was significant (adjusted $p < .001$), while comparisons with ``relative,'' ``close friend,'' and ``co-worker'' were not significant (all adjusted $p \geq .376$).} When we compared ``relative" with other initiators, it ranked higher, resulting in significantly higher scores of acceptability in $\geq$ 31\% of cases; \hl{with Holm--Bonferroni correction, ``relative'' differed significantly from ``distant friend'' (adjusted $p < .001$), but not from ``close friend'' or ``co-worker'' (both adjusted $p = 1$).} When ``close friend" is compared to ``distant friend" and ``co-worker," it ranks higher than both of them, scoring higher acceptability in $\geq$ 30\% of cases; \hl{with Holm--Bonferroni correction, ``close friend'' differed significantly from ``distant friend'' (adjusted $p < .001$), but not from ``co-worker'' (adjusted $p = 1$).} Lastly, when comparing ``distant friend" with ``co-worker," ``co-worker" results in significantly higher scores of acceptability in 36\% of cases; \hl{with Holm--Bonferroni correction, ``distant friend'' differed significantly from ``co-worker'' (adjusted $p = .042$).} Overall, close relationships like family member, relative, and close friend are less likely to cause conflicts if access is restricted than a distant friend.


\begin{figure}[!htp]
\centering 
\includegraphics[width=0.5\textwidth]{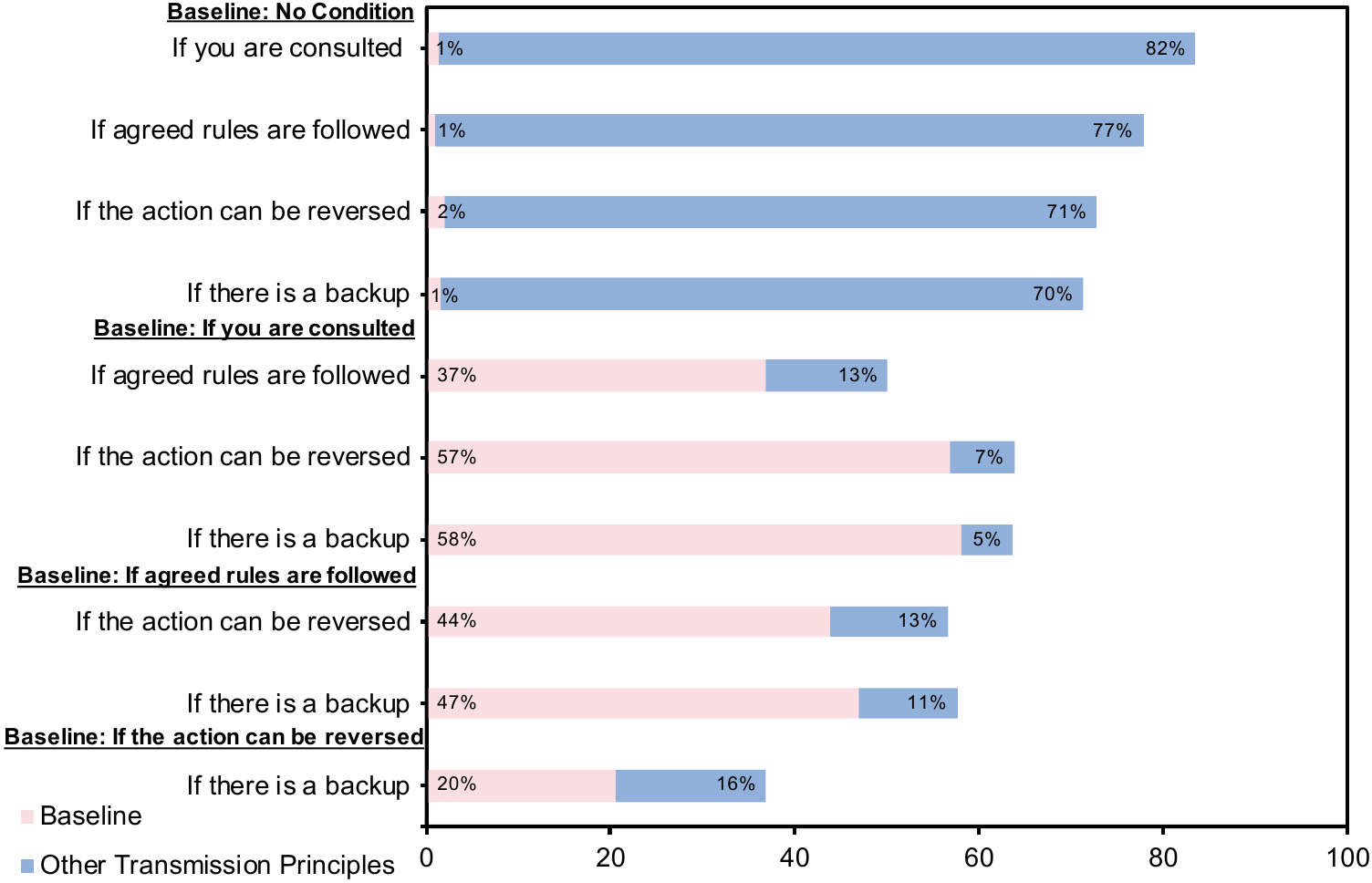}
\vspace{-5pt}
\caption{Effect of transmission principles on acceptability for permission setting: The percentage of cases when comparing between transmission principles.}
\Description{Horizontal stacked bar chart showing the effect of transmission principles on permission setting acceptability based on pairwise Wilcoxon signed-rank tests. Pink represents the baseline transmission principle and blue represents the other transmission principle. Percentages indicate the proportion of cases in which the corresponding transmission principle had significantly higher acceptability than the other transmission principle.}
\label{fig:Restrictingtp}
\end{figure}

\paragraph{Wilcoxon Signed-rank Tests - Transmission Principles.} We also performed the same tests for transmission principles (Figure \ref{fig:Restrictingtp}). We first evaluated the effect of having no transmission principles on the scenario, and we found that adding transmission principles results in significantly higher scores of acceptability in $\geq$ 70\% of cases compared to when there are none. When ``if you are consulted" is the baseline, it results in significantly higher scores of acceptability in $\geq$ 37\% of cases. When comparing ``if agreed rules are followed" with the rest of the transmission principles, it results in significantly higher scores of acceptability in $\geq$ 44\% of cases. When ``if the action can be reversed" is compared to ``if there is a backup," it ranks higher, scoring a higher acceptability in 20\% of the cases. \hl{All transmission principles differed significantly in acceptability (all Holm--Bonferroni-adjusted $p < .001$), except when comparing ``Reversible'' against ``Backup'' ($p = .542$)}. Overall, our results suggest that the lack of transmission principles is highly likely to cause conflicts, and consulting others before changing permission is more acceptable.

\begin{figure}[!htp]
\centering 
\includegraphics[width=0.4\textwidth]{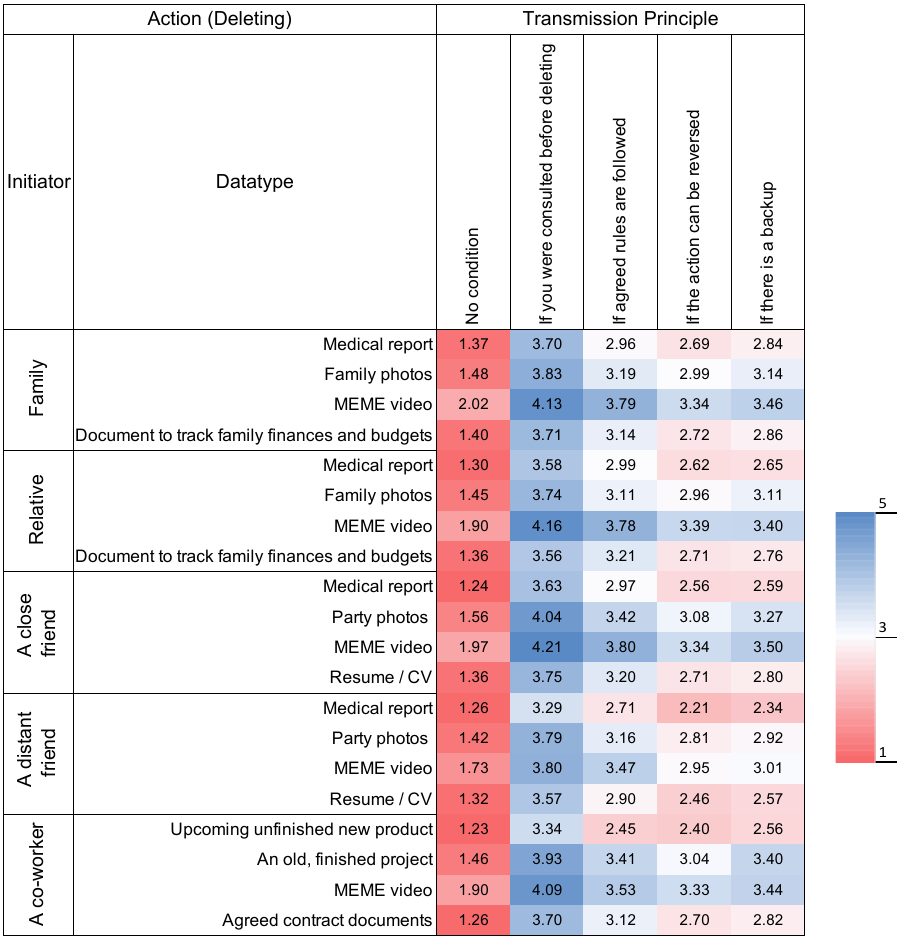}
\vspace{-5pt}
\caption{Average acceptability scores for Deletion}
\Description{Heat map showing average acceptability ratings for deleting different datatypes from different initiators under different transmission principles. Rows group editing scenarios by initiator and datatype, while colors represent average acceptability ratings from 1 to 5, with red indicating lower acceptability, white indicating moderate acceptability, and blue indicating higher acceptability.}
\label{fig:Deleting}
\end{figure}

\subsubsection{Deleting data}
Similarly to other actions, the acceptability of deletion (Figure~\ref{fig:Deleting}) is low when no transmission principles are specified (1.23 – 2.02), followed by ``If the action can be reversed'' (2.21-3.38) and ``If there is a backup'' (2.34 – 3.50). Deletion becomes more acceptable when individuals are consulted first (3.29 – 4.21).

In terms of data types, the deletion of ``MEME videos'' (1.90 – 4.21) is more acceptable than for other data types. Deleting ``Medical reports'' has a low acceptability rate (1.24 – 3.70) for all initiators outside of work contexts, while ``Upcoming unfinished new product'' had the lowest acceptability rate of 1.23 - 3.34 in work context.


\begin{figure}[!htp]
\centering 
\includegraphics[width=0.45\textwidth]{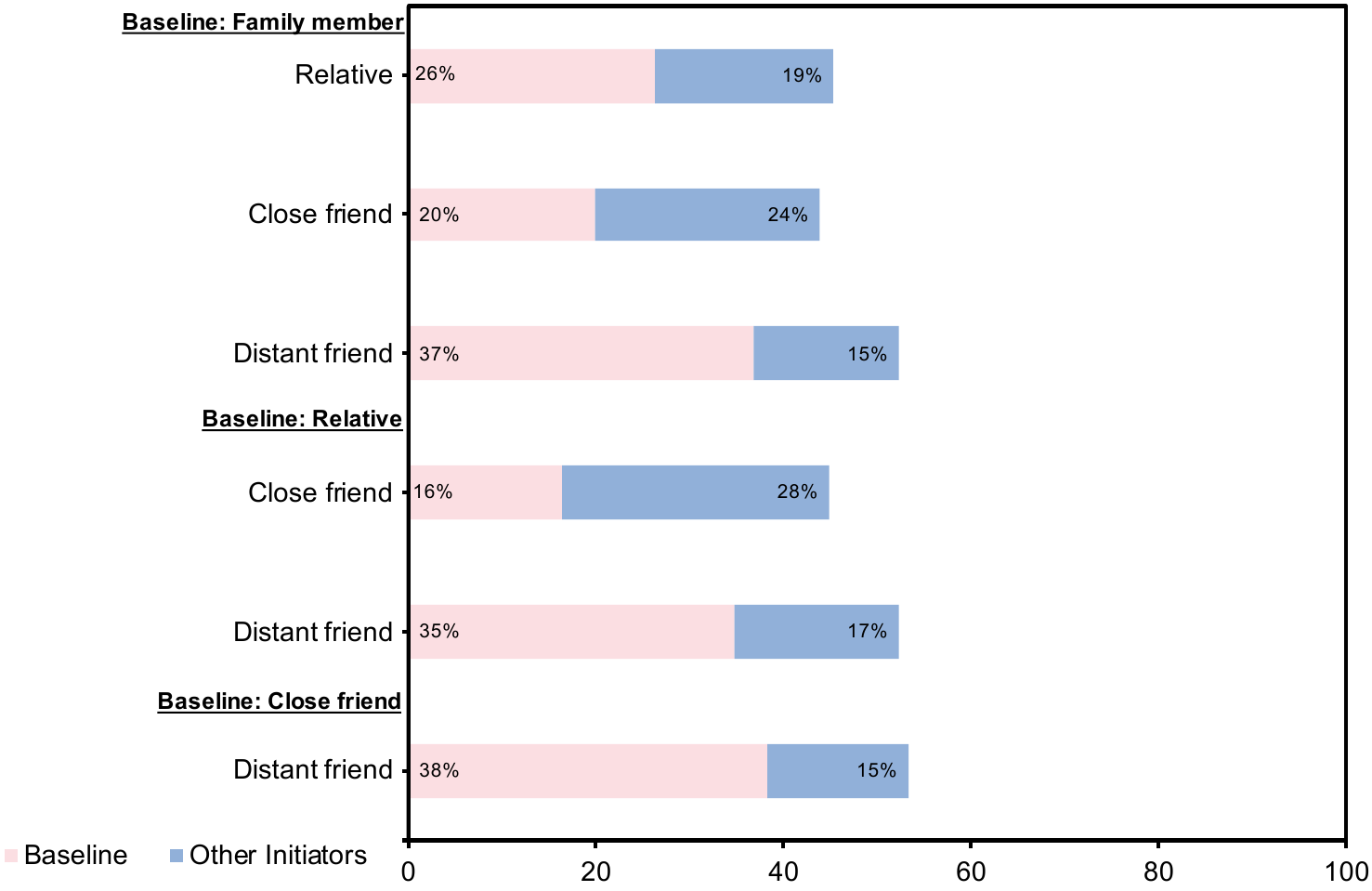}
\vspace{-5pt}
\caption{Effect of initiators on acceptability for deleting: The percentage of cases when comparing between initiators.}
\Description{Horizontal stacked bar chart showing the effect of initiators on deleting acceptability based on pairwise Wilcoxon signed-rank tests. Pink represents the baseline initiator and blue represents the other initiator. Percentages indicate the proportion of cases in which the corresponding initiator had significantly higher acceptability than the other initiator.}
\label{fig:Deletingin}
\end{figure}

\paragraph{Wilcoxon Signed-rank Tests - Initiators.} To evaluate the effect of initiators on the acceptability of deletion (Figure~\ref{fig:Deletingin}), we first used ``family member" as a baseline (baseline = Family) and ranked it against other initiators. ``A family member" resulted in significantly higher scores of acceptability in $\geq$ 26\% of cases when compared to ``relative" and ``distant friend," but ranked lower against ``close friend," which had higher acceptability scores in 24\% of the cases. When the baseline is ``relative" and is compared to other initiators, it resulted in significantly higher scores of acceptability in 35\% of cases when compared to ``distant friend,” but scores of acceptability were low in 16\% of cases when compared to ``close friend." Lastly, we compared ``close friend" with ``distant friend" and found that ``close friend" resulted in significantly higher scores of acceptability in $\geq$ 38\% of cases. \hl{Across initiator comparisons, significant differences were found only between Family Member and Distant Friend, Relative and Distant Friend, and Close Friend and Distant Friend (all Holm--Bonferroni-adjusted $p < .001$); all other comparisons were not significant ($p = 1$).} Overall, deletion is more acceptable when completed by family members than distant friends, thus less likely to cause conflicts.


\begin{figure}[!htp]
\centering 
\includegraphics[width=0.5\textwidth]{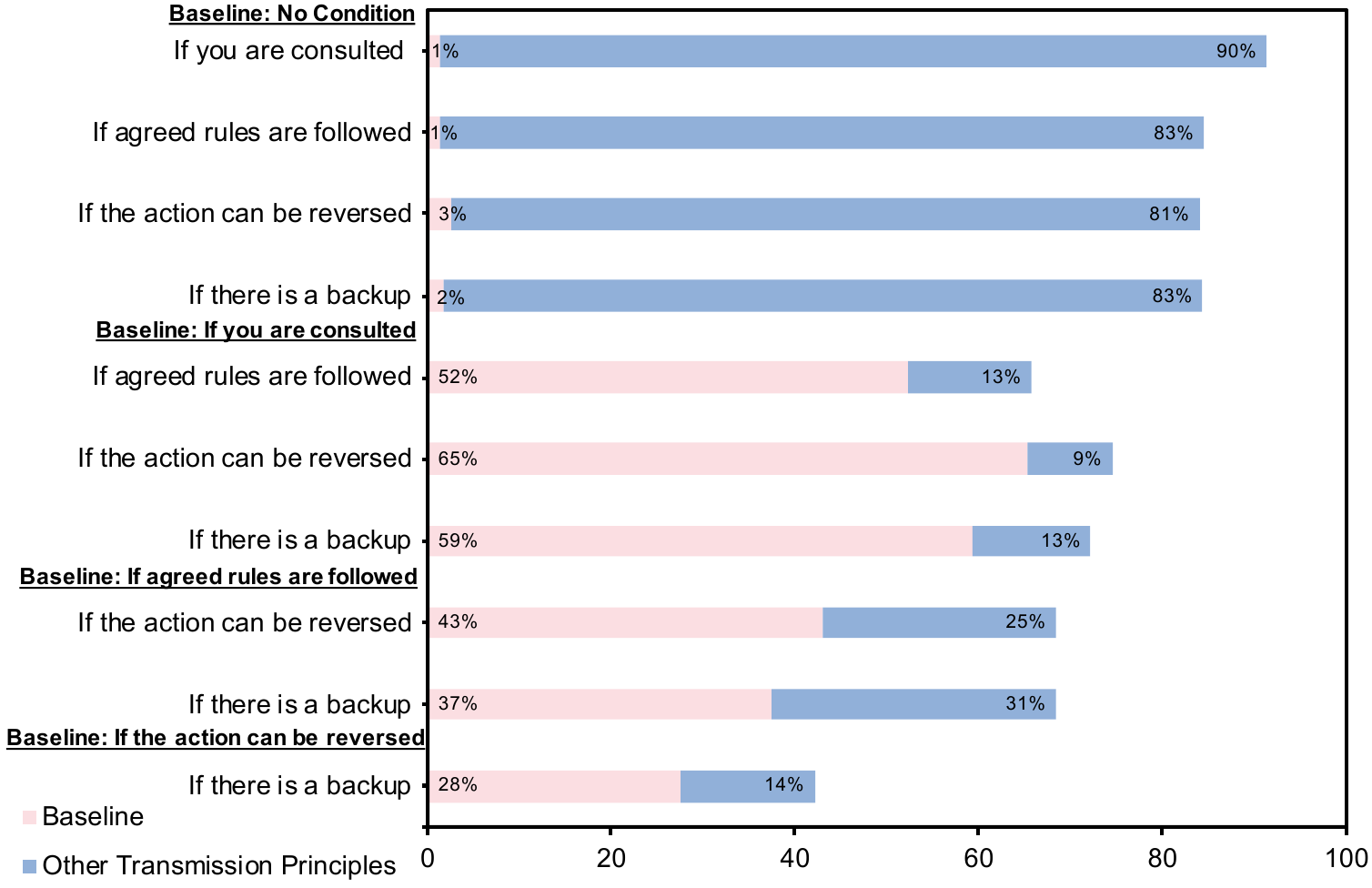}
\vspace{-5pt}
\caption{Effect of transmission principles on acceptability for deleting: The percentage of cases when comparing between transmission principles.}
\Description{Horizontal stacked bar chart showing the effect of transmission principles on deleting acceptability based on pairwise Wilcoxon signed-rank tests. Pink represents the baseline transmission principle and blue represents the other transmission principle. Percentages indicate the proportion of cases in which the corresponding transmission principle had significantly higher acceptability than the other transmission principle.}
\label{fig:Deletingtp}
\end{figure}

\paragraph{Wilcoxon Signed-rank Tests - Transmission Principles.} We also performed the same tests for transmission principles (Figure \ref{fig:Deletingtp}). We first evaluated the effect of having no transmission principles on the scenario, and we found that adding transmission principles results in significantly higher scores of acceptability in $\geq$ 81\% of cases compared to when there is ``no condition." When the baseline is ``if you are consulted" and compared against other transmission principles, it results in significantly higher scores of acceptability in $\geq$ 52\% of cases. ``If agreed rules are followed" is compared against ``if the action can be reversed" and ``if there is a backup," resulting in significantly higher acceptability in $\geq$ 37\% of cases. Lastly, we compared ``if the action can be reversed" with ``if there is a backup" and found that it results in significantly higher scores of acceptability in $\geq$ 28\% of cases. \hl{All transmission principles differed significantly in acceptability (all Holm--Bonferroni-adjusted $p < .001$)}. Overall, these results indicate that ``if you are consulted," ``if agreed rules are followed," and ``if the action can be reversed" are more likely to mitigate conflicts related to deletion than ``if there is a backup." However, having no conditions is highly likely to lead to conflicts.

\subsection{\revise{General Acceptability Rules}}
\label{subsec:rules}

\begin{table*}[h]
\centering
\footnotesize
\caption{Interpretable decision-tree rules for each action.}
\resizebox{\textwidth}{!}{%
\begin{tabular}{llcc}
\toprule
\textbf{Action} & \textbf{Rules} & \textbf{Samples ($N$)} & \textbf{Precision ($P$)} \\
\midrule
\multirow{4}{*}{\textbf{\textit{Editing}}}
& \texttt{\yes{IF Consulted AND datatype = Familyphotos $\rightarrow$ Acceptable} }& \yes{279} & \yes{0.832-0.872} \\
& \texttt{\yes{IF Consulted AND datatype = FinishedProject $\rightarrow$ Acceptable} }& \yes{132} & \yes{0.861} \\
& \texttt{\no{IF NoCondition  $\rightarrow$ Unacceptable}}  & \no{1470}& \no{0.870-0.948} \\

\midrule
\multirow{3}{*}{\textbf{\textit{Deletion}}}
& \texttt{\yes{IF Consulted AND datatype = MEMEVideo  $\rightarrow$ Acceptable}} & \yes{678} & \yes{0.812-0.907}\\
& \texttt{\yes{IF Consulted AND datatype = PartyPhotos $\rightarrow$ Acceptable}} & \yes{276} & \yes{0.864}\\
& \texttt{\no{IF NoCondition $\rightarrow$ Unacceptable}} & \no{2697}&\no{0.847-0.982} \\

\midrule
\textit{\textbf{Permission}}& \texttt{\yes{IF Consulted AND datatype = MEMEVideo $\rightarrow$ Acceptable}} & \yes{642} & \yes{0.826}\\
\textit{\textbf{Change}}& \texttt{\no{IF NoCondition $\rightarrow$ Unacceptable}} & \no{2736} & \no{0.819-0.961} \\

\midrule
\multirow{5}{*}{\textbf{\textit{Sharing}}}
& \texttt{\yes{IF Consulted AND datatype $\neq$ MedicalReport AND recipient $\neq$ Unknownperson $\rightarrow$ Acceptable}} & \yes{6409} & \yes{0.854} \\



& \texttt{\no{IF NoCondition AND datatype = MedicalReport $\rightarrow$ Unacceptable}} & \no{7002} & \no{0.851-0.958} \\
& \texttt{\no{IF NoCondition AND datatype = MEMEVideo AND initiator = CoWorker AND recipient $\neq$ CoWorker $\rightarrow$ Unacceptable}} & \no{398} & \no{0.879} \\
& \texttt{\no{IF NoCondition AND datatype = Familyphotos AND recipient = Unknownperson $\rightarrow$ Unacceptable}} & \no{267} & \no{0.914} \\
\bottomrule
\multicolumn{4}{l}{\small Note: Acceptable rules are marked in \colorbox{Second}{blue}, unacceptable rules are marked in \colorbox{Best}{red}.}\\
\multicolumn{4}{l}{\small \hspace{0.6cm} Rules are merged and filtered for clarity, with precision reported as a range when derived from multiple sources.}\\
\end{tabular}}
\label{tab:decisiontree_rules_cleaned}
\end{table*}

To answer RQ3, \revise{we implemented decision tree classifiers to extract general acceptability rules for each action in the cloud. We were specifically interested in deriving generalizable rules that predict when collaborative actions are likely to cause MCs, while also revealing action-specific differences.}

Decision tree classification is a rule-based machine learning method that models how combinations of input features lead to specific outcomes, producing interpretable ``if–then'' rules that are both predictive and human-readable~\cite{quinlan1986induction, lundberg2020local, pedregosa2011scikit}. We trained separate decision tree classifiers for each action using the CART algorithm~\cite{breiman2017classification} in scikit-learn~\cite{pedregosa2011scikit}. Because each action type involves a distinct set of contextual parameters, separate models were necessary. For instance, sharing scenarios include the identity of the recipient, a parameter not applicable to deletion or permission changes. Decision trees were chosen for their ability to capture non-linear interactions between contextual factors (e.g., relationship type, data sensitivity, consultation) while maintaining interpretability, which is essential for uncovering implicit social norms. Prior to training, we binarized the acceptability variable 
and removed neutral responses. All categorical features were one-hot encoded to ensure compatibility with the model.

We trained shallow decision trees for each action, using constrained depth and minimum leaf size to encourage concise, high-support rules\footnote{We used \textit{max\_depth} = $4$, \textit{min\_samples\_leaf} = $25$, and \textit{class\_weight} = \textit{``balanced''}.}. Shallow trees were particularly well-suited to our aims: by limiting depth, we encouraged the model to learn more general, broadly applicable rules that align with the goal of uncovering shared normative expectations. Each resulting rule took the form of a human-interpretable ``if–then'' statement, such as

\begin{center}
\texttt{IF Parameter\(_1\) AND Parameter\(_2\) AND ... $\rightarrow$ Acceptable/Unacceptable (samples=N, precision=P)}
\end{center}

Here, N indicates how many training examples match the rule’s conditions (i.e., land in that leaf), and P is the proportion of those examples for which the predicted label (acceptable/unacceptable) is correct. To ensure interpretability and generalisability, we filtered the rules in two stages: first by retaining only rules with high precision ($\geq 0.80$) and sufficient support (e.g., $\geq 50$ examples), and second through manual review to improve interpretability, remove redundancy, and highlight robust normative patterns across actions. In several cases, the initial decision trees generated multiple rules that differed only by one parameter but led to identical predictions. For example, rules such as \texttt{IF Consulted AND datatype = Familyphotos AND initiator = Family $\rightarrow$ Acceptable} and \texttt{IF Consulted AND datatype = Familyphotos AND initiator $\neq$ Family $\rightarrow$ Acceptable} were merged into a single, more general rule: \texttt{IF Consulted AND datatype = Familyphotos $\rightarrow$ Acceptable}. Since both branches led to the same classification, and their combination covers the entire input space for the given feature, this merged rule offers a cleaner summary without loss of predictive meaning.

When merging rules, we considered both precision ($P$) and support (sample size, $N$). For $N$, we summed the number of instances from each rule, as the merged rules applied to non-overlapping subsets of the data. This is justified by the fact that decision tree leaves are disjoint by design, eliminating the risk of double-counting. For $P$, we reported a range (e.g., 0.85 to 0.91) to reflect variation in precision across subgroups and to avoid implying false certainty through averaging. This approach preserves both the interpretability and fidelity of the original model.


\subsubsection{Rules extracted}

Table~\ref{tab:decisiontree_rules_cleaned} presents the final filtered rule set. Below, we summarize general trends, highlight cross-action differences, and provide interpretations for each action type.

\textit{General Patterns.} Across all four actions, a consistent pattern emerged: consultation strongly increases acceptability, while the absence of any stated condition (i.e., no condition) almost universally leads to unacceptable judgments. Rules predicting acceptability tend to be more context-specific, often requiring particular combinations of consultation and data type (e.g., memes or family photos). In contrast, unacceptable rules are often broader and more absolute, particularly under no condition. 

\textit{Differences Across Actions.} Although consultation improves acceptability across all actions, the structure of the \revise{underlying acceptability judgments varies}. Some actions exhibit highly rigid expectations, where consultation is effectively mandatory, while others allow limited flexibility depending on content sensitivity or recipient characteristics.


\textit{Editing.} Editing is \revise{associated with the strongest coordination expectations.} 
Rules indicate that acceptability emerges almost exclusively when consultation occurs, even for low-stakes or familiar content. Without consultation, editing actions are consistently judged as unacceptable, suggesting that users treat editing as a form of co-authorship requiring explicit agreement.

\textit{Deletion.} Acceptability judgments reflect concerns about irreversibility. Users are willing to allow deletion of lightweight, non-sensitive content, but only if others are consulted, while NoCondition rules overwhelmingly predict rejection. 

\textit{Permission Change.} Permission changes exhibit the most rigid pattern. Any modification of access rights without consultation is classified as unacceptable, even for non-sensitive data. 

\textit{Sharing.} Sharing \revise{acceptability patterns} are comparatively more nuanced than other actions. Acceptability depends on both the recipient and data type. Users reject sharing under NoCondition, especially when sensitive content or unfamiliar recipients are involved. Even for less sensitive content, sharing that crosses social or organizational boundaries without safeguards is typically seen as unacceptable.

\section{Discussion}


\subsection{Being Consulted Favours Acceptability, but is it Feasible in Practice?}

Across all actions, 
``If you are Consulted'' had the highest average acceptability scores (with all the comparison tests being significant even after correction), and was the only transmission principle with consistently positive average acceptability scores \revise{regardless of context.}
This aligns with previous empirical evidence of actual MCs in the cloud \cite{alhelali2023multiuser}, which suggested that obtaining consent before \revise{acting} may prevent MCs in the cloud, \revise{as it promotes a sense of control over collaborative activities and fosters trust among collaborators.} 

These findings also align with other domains in which MCs happen, like IoT and social media \cite{Apthorpe18Discovering,li2019hideme,olteanu2018consensual}, \revise{where users similarly prefer to be consulted before actions are taken.} 
\revise{However, this preference does not indicate support for traditional notice-and-choice models, which are known to be insufficient in practice~\cite{sloan2014beyond,cranor2012necessary}. Rather, these preferences reflect unmet expectations in current cloud systems, reinforcing the idea that collaborators value having a say in decisions affecting their data -- consistent with the notion of a social contract governing group behavior~\cite{rosenfeld1984contract}.} 

However, \revise{implementing consultation mechanisms in cloud infrastructures poses significant challenges. Unlike social media~\cite{li2019hideme,olteanu2018consensual}, cloud consent mechanisms are harder to implement as they can become burdensome at scale, difficult to automate without users losing control, and complex to negotiate when collaborators have conflicting preferences.} 
\revise{Rather than relying on explicit consent mechanisms, our findings suggest that lightweight alternatives -- such as automated notifications or conflict detection tools -- may better address users' unmet expectations while remaining practical to implement.} Therefore, this opens up an important research avenue on methods and tools to facilitate and scale consent in collaborative cloud environments. 


\subsection{Default Settings vs. Personalization}

Our analysis revealed \revise{acceptability patterns} 
that could inform default privacy and security settings for cloud collaboration, aiming to mitigate MCs. Specifically, 
all actions are deemed unacceptable when no conditions are specified, 
suggesting that default settings \revise{enabling} 
mitigations or consultations mechanisms could be effective. \revise{While platforms like Google Drive and OneDrive provide version history that could potentially support automated notifications,} implementing such defaults presents challenges depending on data type~\cite{kitsiou2025self} -- reverting document edits is straightforward with existing version control, whereas reverting photo edits may require tools not all users possess.

Our findings also indicate that \revise{acceptability judgments surrounding} 
collaborative actions vary across social contexts (e.g., family, friends, work). While mechanisms allowing users to specify the context of use, similar to those found in social media and smartphone platforms~\cite{patil2005gets,wisniewski2017making,habib2022evaluating}, may seem advantageous, implementing them in the cloud could raise additional privacy concerns. Users may worry that the providers will gain insights into their cloud usage habits~\cite{peras2022conceptualization}. Moreover, defining social contexts can be challenging; for instance, a shared folder among colleagues who are also friends may contain files of a personal nature.

Beyond the \revise{acceptability patterns} 
that we observed emerging, there is considerable room for \emph{personalization}, as many situations 
did not yield consensus among participants. 
While our general rules have high precision, they cover only a limited range of situations. Future work could explore automated tools that refine acceptability judgments for individual users starting from widely-accepted baseline preferences. A key challenge here is that different users may have conflicting preferences for the same context, making reconciliation and negotiation an interesting direction for future research.

\subsection{\revise{Privacy and Productivity Concerns}} 
One surprising result is that actions involving \emph{sensitive} data types (e.g., medical reports and agreed contract documents) are mostly unacceptable even when content is secured, the action can be reversed, or a backup exists. We believe this is because: (1) people are particularly cautious with sensitive data regardless security measures, (2) there is a lack of trust over what others could potentially do with the data, and (3) privacy loss can be irreversible. \revise{These findings suggest that cloud platforms should treat sensitive data as a special category with stricter default protections, regardless of available mitigation mechanisms.} 

We also found that editing, restricting permissions, or deleting what may be regarded as \emph{useful} data types (e.g., upcoming unfinished new products) is unacceptable even when mitigations exist, likely because people are reluctant to compromise valuable intellectual property or damage critical information that contributes to decision-making. \revise{This highlights a productivity dimension of cloud MCs beyond privacy -- suggesting that conflict detection tools should account for both data sensitivity and the work-in-progress status of shared files, consistent with prior work~\cite{alhelali2023multiuser}.}



\subsection{Limitations and Future work}
\revise{As with all vignette studies, participants' judgments about hypothetical scenarios may differ from real-world situations. While observational studies would offer greater ecological validity, they would lack the control needed to systematically isolate contextual effects. Our internally valid vignette-based approach thus offers an important contribution that can complement future field studies.} 
Our scenarios do not cover all possible cloud use cases. We did not include ``purpose" as part of our transmission principles because it made the scenarios too difficult to formulate and measure. However, we acknowledge, based on other CI studies~\cite{Apthorpe18Discovering,Naeini17Privacy}, that purpose has a significant impact on acceptability. Therefore, as part of future studies, we plan to consider other transmission principles, including not only purpose but also consequence, which we believe may influence acceptability. \revise{Our study focuses on conflicts among collaborating users and does not account for non-users whose information may be contained within shared files. Future work could extend our framework to model non-users as additional data subjects, building on recent work in related domains~\cite{niksirat2025addressing,liu2025idpfilter}.} Also, we did not consider other cloud actions, such as adding third-party applications, which are also used in collaborative cloud settings~\cite{harkous2017if}. Finally, future research could explore resolution strategies for managing MCs. 


\section{Conclusion}
In this paper, we report on a large-scale vignette-based study (n=1,000; 131 scenarios) concerning \revise{acceptability judgments in cloud collaboration that influence security and privacy multiuser conflicts}. Our results extend previous qualitative research~\cite{alhelali2023multiuser} by providing the first systematic quantitative examination of how contextual factors influence the acceptability of collaborative cloud actions. We find that consultation is the strongest predictor of acceptability across all contexts, while the absence of specified conditions consistently leads to low acceptability and higher conflict likelihood. We also reveal that cloud collaboration uniquely involves actions (editing, deleting, restricting access) affecting both privacy and productivity. We extract generalizable decision tree rules that can be directly implemented as conflict detection algorithms and inform default settings for cloud platforms, providing actionable guidance for reducing MCs and fostering effective collaboration. 



\bibliographystyle{ACM-Reference-Format}
\bibliography{sample-base}

\clearpage
\appendix
\section{Demographics}

\begin{table}[!htp]
\centering
\scriptsize
\caption{Participants' Demographics}

\begin{tabular}{lc|lc}
\hline
&  \textbf{\# Part. }& & \textbf{\# Part. }\\ [0.5ex] 
\hline
\textbf{Gender} & &  \textbf{Cloud services }\\
Female& 477 & Dropbox & 309 \\
Male&  499& Google Drive & 921\\
Other/N/A & 24& iCloud &  340 \\
\cline{1-2}
\textbf{Age} & & OneDrive &  543 \\
18-24 & 406 & Box &  14\\
\cline{3-4}
25-34 & 404 & \textbf{Cloud Access} & \\
35-44 & 113 & Smartphone & 873 \\ 
45-54 & 53 & Tablet &  150 \\ 
55-64 & 19 & Desktop &  467 \\
65-74 & 5 & Laptop & 708\\ 
\hline
\textbf{Sharing Cloud folders/files}  & & \textbf{Period of Cloud usage}& \\
Daily &  173 & 1 year &  26\\
Weekly & 424 & 2 years &  88 \\
Monthly & 372 & 3 years &  113 \\
Yearly & 31 & 4 years &  62 \\
\cline{1-2}
\textbf{Educational} & & > 4 years & 711 \\
\cline{3-4}
%
Professional degree & 85 \\
Postgraduate degree &  178 \\
Undergraduate degree &  378 \\
High school/College & 349  \\
No formal education & 2 \\
Prefer not to say &  8 \\
\end{tabular}
\label{table:Demographics}
\end{table}

\section{Holm--Bonferroni Correction Results}
\label{app:holm}


\section*{Supplementary material}

| | Comparison | P-values | Holm–Bonferroni Adjusted P-values | Holm_Significant |
|---|---|---|---|---|
| **Action** | **Changing permission settings** | | | |
| Transmission Principle | No Condition vs Consulted | 0.000000000000 | 0 | TRUE |
| | No Condition vs Agreed Rules | 0.000000000000 | 0 | TRUE |
| | No Condition vs Reversible | 0.000000000000 | 0 | TRUE |
| | No Condition vs Backup | 0.000000000000 | 0 | TRUE |
| | Consulted vs Agreed Rules | 0.000000000000 | 0 | TRUE |
| | Consulted vs Reversible | 0.000000000000 | 0 | TRUE |
| | Consulted vs Backup | 0.000000000000 | 0 | TRUE |
| | Agreed Rules vs Reversible | 0.000000000000 | 0 | TRUE |
| | Agreed Rules vs Backup | 0.000000000000 | 0 | TRUE |
| | Reversible vs Backup | 0.027103332739 | 0.542066655 | FALSE |
| | | | | |
| Initiator | Family Member vs Relative | 0.191401928315 | 1 | FALSE |
| | Family Member vs Close Friend | 0.073355061141 | 1 | FALSE |
| | Family Member vs Distant Friend | 0.000000000000 | 0 | TRUE |
| | Family Member vs Co-worker | 0.017885295238 | 0.3755912 | FALSE |
| | Relative vs Close Friend | 0.392623208784 | 1 | FALSE |
| | Relative vs Distant Friend | 0.000000000000 | 0 | TRUE |
| | Relative vs Co-worker | 0.091661147491 | 1 | FALSE |
| | Close Friend vs Distant Friend | 0.000000000000 | 0 | TRUE |
| | Close Friend vs Co-worker | 0.679104814490 | 1 | FALSE |
| | Distant Friend vs Co-worker | 0.001550580675 | 0.041865678 | TRUE |
| **Action** | **Editing** | | | |
| Transmission Principle | No Condition vs Consulted | 0.000000000000 | 0 | TRUE |
| | No Condition vs Agreed Rules | 0.000000000000 | 0 | TRUE |
| | No Condition vs Reversible | 0.000000000000 | 0 | TRUE |
| | No Condition vs Backup | 0.000000000000 | 0 | TRUE |
| | Consulted vs Agreed Rules | 0.000000000000 | 0 | TRUE |
| | Consulted vs Reversible | 0.000000000000 | 0 | TRUE |
| | Consulted vs Backup | 0.000000000000 | 0 | TRUE |
| | Agreed Rules vs Reversible | 0.000000000000 | 0 | TRUE |
| | Agreed Rules vs Backup | 0.000000000000 | 0 | TRUE |
| | Reversible vs Backup | 0.029864502971 | 0.567425556 | FALSE |
| | | | | |
| Initiator | Family Member vs Relative | 0.003677697466 | 0.084587042 | FALSE |
| | Family Member vs Close Friend | 0.000000000000 | 0 | TRUE |
| | Family Member vs Distant Friend | 0.000000000000 | 0 | TRUE |
| | Family Member vs Co-worker | 0.000000000000 | 0 | TRUE |
| | Relative vs Close Friend | 0.070568153764 | 1 | FALSE |
| | Relative vs Distant Friend | 0.000000000000 | 0 | TRUE |
| | Relative vs Co-worker | 0.211808289838 | 1 | FALSE |
| | Close Friend vs Distant Friend | 0.000000000000 | 0 | TRUE |
| | Close Friend vs Co-worker | 0.641659524295 | 1 | FALSE |
| | Distant Friend vs Co-worker | 0.000000000000 | 0 | TRUE |
| **Action** | **Deleting** | | | |
| Transmission Principle | No Condition vs Consulted | 0.000000000000 | 0 | TRUE |
| | No Condition vs Agreed Rules | 0.000000000000 | 0 | TRUE |
| | No Condition vs Reversible | 0.000000000000 | 0 | TRUE |
| | No Condition vs Backup | 0.000000000000 | 0 | TRUE |
| | Consulted vs Agreed Rules | 0.000000000000 | 0 | TRUE |
| | Consulted vs Reversible | 0.000000000000 | 0 | TRUE |
| | Consulted vs Backup | 0.000000000000 | 0 | TRUE |
| | Agreed Rules vs Reversible | 0.000000000000 | 0 | TRUE |
| | Agreed Rules vs Backup | 0.000000000000 | 0 | TRUE |
| | Reversible vs Backup | 0.000000000000 | 0 | TRUE |
| | | | | |
| Initiator | Family Member vs Relative | 0.456763554959 | 1 | FALSE |
| | Family Member vs Close Friend | 0.529103476059 | 1 | FALSE |
| | Family Member vs Distant Friend | 0.000000000000 | 0 | TRUE |
| | Relative vs Close Friend | 0.241681747424 | 1 | FALSE |
| | Relative vs Distant Friend | 0.000000000000 | 0 | TRUE |
| | Close Friend vs Distant Friend | 0.000000000000 | 0 | TRUE |
| **Action** | **Sharing** | | | |
| Transmission Principle | No Condition vs Consulted | 0.000000000000 | 0 | TRUE |
| | No Condition vs Agreed Rules | 0.000000000000 | 0 | TRUE |
| | No Condition vs Reversible | 0.000000000000 | 0 | TRUE |
| | No Condition vs Content is Secured | 0.000000000000 | 0 | TRUE |
| | Consulted vs Agreed Rules | 0.000000000000 | 0 | TRUE |
| | Consulted vs Reversible | 0.000000000000 | 0 | TRUE |
| | Consulted vs Content is Secured | 0.000000000000 | 0 | TRUE |
| | Agreed Rules vs Reversible | 0.000000000000 | 0 | TRUE |
| | Agreed Rules vs Content is Secured | 0.000000000000 | 0 | TRUE |
| | Reversible vs Content is Secured | 0.000000000000 | 0 | TRUE |
| | | | | |
| Initiator | Family Member vs Relative | 0.000000000000 | 0 | TRUE |
| | Family Member vs Close Friend | 0.000000000000 | 0 | TRUE |
| | Family Member vs Distant Friend | 0.000000000000 | 0 | TRUE |
| | Family Member vs Co-worker | 0.000000000000 | 0 | TRUE |
| | Relative vs Close Friend | 0.001718628741 | 0.042965719 | TRUE |
| | Relative vs Distant Friend | 0.000000000000 | 0 | TRUE |
| | Relative vs Co-worker | 0.000803678003 | 0.022502984 | TRUE |
| | Close Friend vs Distant Friend | 0.004829256315 | 0.106243639 | FALSE |
| | Close Friend vs Co-worker | 0.417268828871 | 1 | FALSE |
| | Distant Friend vs Co-worker | 0.052243928192 | 0.835902851 | FALSE |
| | | | | |
| Recipient | Family Member vs Relative | 0.000000000000 | 0 | TRUE |
| | Family Member vs Friend of a Family Member | 0.000000000000 | 0 | TRUE |
| | Family Member vs Close Friend | 0.000000000000 | 0 | TRUE |
| | Family Member vs Distant Friend | 0.000000000000 | 0 | TRUE |
| | Family Member vs Friend of a Friend | 0.000000000000 | 0 | TRUE |
| | Family Member vs Co-worker | 0.000000000000 | 0 | TRUE |
| | Family Member vs Manager | 0.000000000000 | 0 | TRUE |
| | Family Member vs Client | 0.000000000000 | 0 | TRUE |
| | Family Member vs Unknown Person | 0.000000000000 | 0 | TRUE |
| | Relative vs Friend of a Family Member | 0.000000000000 | 0 | TRUE |
| | Relative vs Close Friend | 0.000000000000 | 0 | TRUE |
| | Relative vs Distant Friend | 0.000000000000 | 0 | TRUE |
| | Relative vs Friend of a Friend | 0.000000000000 | 0 | TRUE |
| | Relative vs Co-worker | 0.000000000000 | 0 | TRUE |
| | Relative vs Manager | 0.000000000000 | 0 | TRUE |
| | Relative vs Client | 0.000000000000 | 0 | TRUE |
| | Relative vs Unknown Person | 0.000000000000 | 0 | TRUE |
| | Friend of a Family Member vs Close Friend | 0.000000000000 | 0 | TRUE |
| | Friend of a Family Member vs Distant Friend | 0.000000000000 | 0 | TRUE |
| | Friend of a Family Member vs Friend of a Friend | 0.000000000000 | 0 | TRUE |
| | Friend of a Family Member vs Co-worker | 0.001550580675 | 0.041865678 | TRUE |
| | Friend of a Family Member vs Manager | 0.043987654321 | 0.747790123 | FALSE |
| | Friend of a Family Member vs Client | 0.000000000000 | 0 | TRUE |
| | Friend of a Family Member vs Unknown Person | 0.000000000000 | 0 | TRUE |
| | Close Friend vs Distant Friend | 0.000000000000 | 0 | TRUE |
| | Close Friend vs Friend of a Friend | 0.000000000000 | 0 | TRUE |
| | Close Friend vs Co-worker | 0.234123456789 | 1 | FALSE |
| | Close Friend vs Manager | 0.037248391752 | 0.670471052 | FALSE |
| | Close Friend vs Client | 0.000000000000 | 0 | TRUE |
| | Close Friend vs Unknown Person | 0.000000000000 | 0 | TRUE |
| | Distant Friend vs Friend of a Friend | 0.434123456789 | 1 | FALSE |
| | Distant Friend vs Co-worker | 0.000000000000 | 0 | TRUE |
| | Distant Friend vs Manager | 0.000000000000 | 0 | TRUE |
| | Distant Friend vs Client | 0.000000000000 | 0 | TRUE |
| | Distant Friend vs Unknown Person | 0.000000000000 | 0 | TRUE |
| | Friend of a Friend vs Co-worker | 0.000000000000 | 0 | TRUE |
| | Friend of a Friend vs Manager | 0.000000000000 | 0 | TRUE |
| | Friend of a Friend vs Client | 0.003184729561 | 0.076433509 | FALSE |
| | Friend of a Friend vs Unknown Person | 0.000000000000 | 0 | TRUE |
| | Co-worker vs Manager | 0.259183746251 | 1 | FALSE |
| | Co-worker vs Client | 0.000000000000 | 0 | TRUE |
| | Co-worker vs Unknown Person | 0.000000000000 | 0 | TRUE |
| | Manager vs Client | 0.000000000000 | 0 | TRUE |
| | Manager vs Unknown Person | 0.000000000000 | 0 | TRUE |
| | Client vs Unknown Person | 0.000000000000 | 0 | TRUE |



\end{document}